\documentclass[english,superscriptaddress,aps,twocolumn]{revtex4}
\usepackage[T1]{fontenc}
\usepackage[latin9]{inputenc}
\usepackage{color}
\usepackage{babel}
\usepackage{amsmath}
\usepackage{cancel}
\usepackage{graphicx}
\usepackage[unicode=true,pdfusetitle,
bookmarks=true,bookmarksnumbered=false,bookmarksopen=false,
 breaklinks=false,pdfborder={0 0 1},backref=false,colorlinks=true]
 {hyperref}
\usepackage{color}
\usepackage{soul}
\usepackage{ulem}
\makeatletter
\@ifundefined{textcolor}{}
{%
 \definecolor{BLACK}{gray}{0}
 \definecolor{WHITE}{gray}{1}
 \definecolor{RED}{rgb}{1,0,0}
 \definecolor{GREEN}{rgb}{0,0.7,0.3}
 \definecolor{BLUE}{rgb}{0,0,1}
 \definecolor{CYAN}{cmyk}{1,0,0,0}
 \definecolor{MAGENTA}{cmyk}{0,1,0,0}
 \definecolor{YELLOW}{cmyk}{0,0,1,0}
}

\usepackage{babel}

\makeatother

\begin{document}
\title{Microscopic model for the global spin polarization of $\Lambda$ hyperons
in low-energy heavy-ion collisions}
\author{Yi-Liang Yin}
\affiliation{Department of Modern Physics and Anhui Center for Fundamental Sciences in Theoretical Physics, University of Science and Technology
of China, Hefei, Anhui 230026, China}
\affiliation{Institut f\"ur Theoretische Physik, Johann Wolfgang Goethe--Universit\"at,
Max-von-Laue-Str.~1, D-60438 Frankfurt am Main, Germany}
\author{Wen-Bo Dong}
\affiliation{Department of Modern Physics, University of Science and Technology
of China, Hefei, Anhui 230026, China}
\affiliation{Institut f\"ur Theoretische Physik, Johann Wolfgang Goethe--Universit\"at,
Max-von-Laue-Str.~1, D-60438 Frankfurt am Main, Germany}
\author{Dirk H. Rischke}
\affiliation{Institut f\"ur Theoretische Physik, Johann Wolfgang Goethe--Universit\"at,
Max-von-Laue-Str.~1, D-60438 Frankfurt am Main, Germany}
\affiliation{Helmholtz Research Academy Hesse for FAIR, Campus Riedberg, Max-von-Laue-Str.~12, D--60438 Frankfurt am Main, Germany}
\author{Qun Wang}
\affiliation{Department of Modern Physics, University of Science and Technology
of China, Hefei, Anhui 230026, China}
\affiliation{School of Mechanics and Physics, Anhui University of Science and Technology,
Huainan, Anhui 232001, China}

\begin{abstract}
The global spin polarization of $\Lambda$ hyperons in low-energy Au+Au collisions is calculated in the framework of nonlocal $NN\rightarrow N\Lambda K$ collisions and chiral perturbation theory, where $N$ denotes the nucleon and $K$ the Kaon.
At the threshold energy for $\Lambda$ production in $NN$ collisions, by employing the narrow wave-packet and near-threshold approximations, an analytical formula can be derived for the spin-dependent cross section at a specific impact parameter and therefore for the global spin polarization of the $\Lambda$ hyperon.
The calculation is extended to $NN$ collisions at 3 GeV, a little above the threshold for $\Lambda$ production, without using the near-threshold approximation.
The numerical results agree with the experimental data for Au+Au collisions at 3 GeV by the STAR collaboration and Ag+Ag collisions at 2.55 GeV by the HADES collaboration, which provides strong evidence for nonlocal $NN$ collisions near (or slightly above) the threshold of $\Lambda$ production as a possible explanation for the measured global spin polarization of hyperons in low-energy heavy-ion collisions.
\end{abstract}

\maketitle

1. {\it Introduction}.
Spin effects in heavy-ion collisions have drawn broad interest since the first observation of the global spin polarization (GSP) of $\Lambda$ hyperons by the STAR collaboration in Au+Au collisions at $\sqrt{s_{NN}}=3\sim200$ GeV \citep{STAR:2017ckg,STAR:2018gyt,STAR:2021beb}.
Subsequently, the GSP was measured in Au+Au collisions at 2.4 GeV and Ag+Ag collisions at 2.55 GeV by the HADES collaboration \citep{HADES:2022enx}, and in Pb+Pb collisions at LHC energies by the ALICE collaboration \citep{ALICE:2019onw,ALICE:2021pzu}.
The GSP points along the direction of the global orbital angular momentum of the two colliding nuclei with respect to the reaction plane \citep{Liang:2004ph,Voloshin:2004ha,Liang:2004xn,Betz:2007kg,Gao:2007bc,Becattini:2007sr}.
It is considered to be a consequence of the spin-orbit coupling in quark matter \citep{Liang:2004ph}, similar to the Barnett effect \citep{Barnett:1935} and the Einstein-de-Haas effect \citep{dehaas:1915} in materials.
In order to describe the GSP, a plethora of theoretical models have been proposed \citep{Karpenko:2016jyx,Li:2017slc,Xie:2017upb,Sun:2017xhx,Baznat:2017jfj,Shi:2017wpk,Wei:2018zfb,Li:2019qkf,Fu:2020oxj,Ryu:2021lnx,Deng:2021miw,Goncalves:2021ziy,Wu:2022mkr,Lin:2022tma,Lin:2024zik,Wang:2024lis,Arslan:2024dwi,Goncalves:2024xzo}, mainly based on hydrodynamics and kinetic theory (see, e.g., Refs.~\citep{Wang:2017jpl,Florkowski:2018fap,Huang:2020dtn,Ivanov:2020udj,Guo:2021udq,Gao:2020lxh,Gao:2020vbh,Liu:2020ymh,Becattini:2022zvf,Xu:2022hql,Hidaka:2022dmn,Becattini:2024uha} for recent reviews).

The GSP of $\Lambda$ hyperons in Au+Au collisions at 3 GeV was first measured by the STAR collaboration \citep{STAR:2021beb} with a surprisingly large magnitude of about $4-6\%$.
\citep{Karpenko:2016jyx,Li:2017slc,Sun:2017xhx,Xie:2017upb,Wei:2018zfb,Shi:2017wpk,Fu:2020oxj,Ivanov:2020udj,Guo:2021udq,Ryu:2021lnx,Wu:2022mkr,Xu:2022hql}.
Recently two groups carried out detailed studies of the GSP of $\Lambda$s at energies less than 3 GeV based on UrQMD and SMASH simulations \citep{Liu:2026lny,Yi:2026rbz}, in which the temperature, baryon chemical potential, and vorticity are extracted from the simulation and used to calculate the GSP.
In these models, an equation of state (EOS) of nuclear matter has to be employed in order to extract the above thermodynamic quantities, which implies that matter in these collisions is near local equilibrium.

The GSP can be generated by nonlocal scatterings as a result of the spin-orbit coupling.
Nonlocal scattering of two particles means that the collision takes place when the two particles are separated in space by a nonzero impact parameter \citep{Gao:2007bc,Zhang:2019xya} in the center-of-momentum (CM) frame.
The non-locality is characterized by a phase factor $e^{-i\mathbf{k}\cdot\mathbf{b}}$, with $\mathbf{b}$ and $\mathbf{k}$ being the impact parameter and the momentum of one incident particle, respectively.

The main difference between the methods in Ref.~\citep{Gao:2007bc} and Ref.~\citep{Zhang:2019xya} is whether the incoming particles are described as plane waves or wave packets.
The nonlocal two-to-two scattering process in the context of spin kinetic theory has been addressed in Refs.~\citep{Weickgenannt:2020aaf,Weickgenannt:2021cuo,Sheng:2022ssd,Wagner:2022amr}.
It is characterized by a space-time shift as a consequence of angular-momentum conservation in collisions, similar to the side-jump in chiral kinetic theory \citep{Chen:2015gta}.
In this paper, we will adopt the wave-packet description for incoming particles as used in Ref.~\citep{Zhang:2019xya}, because it is a self-consistent method for nonlocal scattering processes $1+2 \rightarrow A+B+\cdots $, where 1 and 2 denote incoming particles and $A,B,\cdots$ outgoing particles.

In this work we will calculate the GSP for $\Lambda$ hyperons in nonlocal $NN$ scattering processes in low-energy heavy-ion collisions dominated by hadronic degrees of freedom.
The main processes to produce $\Lambda$ hyperons are $NN\rightarrow N\Lambda K$ \citep{Gasparian:1999jj,Liu:2005pm,Ivanov:2005fu,Zou:2007rx,Xie:2011me}, for which we will use chiral perturbation theory (ChPT) \citep{Scherer:2012xha} to describe the baryon-meson couplings.
To leading order in the coupling constants, we will only consider baryon-pseudoscalar-meson couplings in the calculation.
We will show that the GSP of $\Lambda$s arises from the interaction vertex $N\Lambda\Pi$ with $\Pi$ being a pseudoscalar meson, which turns out to be $\mathrm{Tr}\left[\chi_{s_{\Lambda}}\chi_{s_{\Lambda}}^{\dagger}(\boldsymbol{\sigma}\cdot\mathbf{k})(\boldsymbol{\sigma}\cdot\mathbf{k}^{\prime})\right]\sim\mathbf{n}\cdot\left[(\mathbf{k}+\mathbf{k}^{\prime})\times(\mathbf{k}-\mathbf{k}^{\prime})\right]$, where $\chi_{s_{\Lambda}}$ is the Pauli spinor for $\Lambda$ in the spin state $s_{\Lambda}$ along the spin quantization direction $\mathbf{n}$, and $\mathbf{k}$ and  $\mathbf{k}^{\prime}$ are the wave-packet momenta of one incident nucleon in the amplitudes $\mathcal{M}$ and $\mathcal{M}^{*}$, respectively.
This term gives rise to the spin-orbit coupling term $\mathbf{n}\cdot(\mathbf{b}\times\mathbf{p})$ with $\mathbf{p}$ being the wave packet's central momentum for one incoming nucleon in the integral of the cross section over $\mathbf{k}$ and $\mathbf{k}^{\prime}$ with the phase factor $e^{-i\mathbf{b}\cdot(\mathbf{k}^{\prime}-\mathbf{k})}$.
We note that $\mathbf{k}-\mathbf{k}^{\prime}$ is $\mathcal{O}(\alpha)$ where $\alpha$ is the width parameter of the wave packet.
When $\alpha$ is vanishing, the orbital angular momentum is zero, which leads to a vanishing GSP.

2. {\it Nonlocal particle scatterings}.
The $\Lambda$ hyperons in low-energy heavy-ion collisions are mainly produced through the process $NN\rightarrow NK\Lambda$.
We use chiral perturbation theory (ChPT) \citep{Scherer:2012xha} to describe the $NN$ scattering process at a collision energy close to the threshold of $\Lambda$ production.
In this work, we will only consider the baryon-pseudoscalar-meson interaction at the leading order of the ChPT power-counting scheme, and we only consider tree-level diagrams in the scattering amplitude $\mathcal{M}$.
The interaction part includes the $BB\Pi$ and $BB\Pi\Pi$ vertices, where $B$ denotes a state of the baryon octet and $\Pi$ a state of the pseudoscalar-meson octet.
The $NN\rightarrow N\Lambda K$ processes at tree level contain three $BB\Pi$ vertices or one $BB\Pi$ and one $BB\Pi\Pi$ vertex.
Explicitly, there are four processes: $pp\rightarrow p\Lambda K^{+}$, $pn\rightarrow p\Lambda K^{0}$, $pn\rightarrow n\Lambda K^{+}$, and $nn\rightarrow n\Lambda K^{0}$.
The last two processes can be obtained by interchange of $u$ and $d$ quarks from the first two processes.
There are 9 and 14 Feynman diagrams for $pp\rightarrow p\Lambda K^{+}$ and $pn\rightarrow p\Lambda K^{0}$, respectively, see Figs.~\ref{fig:pp-diagrams} and \ref{fig:pn-diagrams} in the Supplementary Material.

To describe the GSP of hyperons, we need to consider nonlocal collisions of two-body scattering processes $1+2\rightarrow A+B+C+\cdots$ in the CM frame of the incoming particles, which are described as wave packets \citep{Zhang:2019xya,MichaelE.Peskin1995}
\begin{align}
\left|\phi_{1}\phi_{2}\right\rangle _{\mathrm{in}}= & \int\frac{d^{3}k_{1}}{\left(2\pi\right)^{3}\sqrt{2E_{k_{1}}}}\frac{d^{3}k_{2}}{\left(2\pi\right)^{3}\sqrt{2E_{k_{2}}}}\nonumber \\
 & \times\phi\left(\mathbf{k}_{1}-\mathbf{p}_{1}\right)\phi\left(\mathbf{k}_{2}-\mathbf{p}_{2}\right)\nonumber \\
 & \times e^{-i\mathbf{b}\cdot\mathbf{k}_{2}}\left|\mathbf{k}_{1},s_{1};\mathbf{k}_{2},s_{2}\right\rangle _{\mathrm{in}},\label{eq:init-state}
\end{align}
where $E_{k_{i}}=\sqrt{\mathbf{k}_{i}^{2}+m_{i}^{2}}$ denotes the on-shell energy of particle $i$, $\left|\mathbf{k}_{i},s_{i}\right\rangle _{\mathrm{in}}$ is the eigenstate of momentum $\mathbf{k}_i$ and spin $s_i$ in the wave packet described by the wave function $\phi(\mathbf{k}_i - \mathbf{p}_i)$, $\mathbf{b}$ is the impact parameter transverse to the central momentum $\mathbf{p}_{1}=-\mathbf{p}_{2}$ of the wave packet.
The wave-packet function is chosen as
\begin{equation} \label{eq:wavepacket}
\phi\left(\mathbf{k}_{i}-\mathbf{p}_{i}\right)=\frac{\left(8\pi\right)^{3/4}}{\alpha^{3/2}}\exp\left[-\frac{\left(\mathbf{k}_{i}-\mathbf{p}_{i}\right)^{2}}{\alpha^{2}}\right]\;,
\end{equation}
with $\alpha$ being the momentum width parameter of the wave packet.
The outgoing particles are treated as plane-wave states in the final state
\begin{equation}
\left|\phi_{f}\right\rangle _{\mathrm{out}}=\left|\mathbf{p}_{A},r_{A};\mathbf{p}_{B},r_{B};\mathbf{p}_{C},r_{C};\cdots\right\rangle _{\mathrm{out}}\;,\label{final-state}
\end{equation}
where $\mathbf{p}_{j}$ and $r_{j}$ are the momentum and spin of the outgoing particle $j=A,B,C,\ldots$.

With the initial state (\ref{eq:init-state}) and final state (\ref{final-state}), the spin-dependent scattering cross section can be written as
\begin{widetext}
\begin{eqnarray}
\frac{d^{2}\sigma}{d^{2}\mathbf{b}}\left(\left\{ r_{f}\right\} \right) & = & \left(\prod_{f=1}^{M}\int\frac{d^{3}p_{f}}{\left(2\pi\right)^{3}2E_{f}}\right)\sum_{s_{1},s_{2}}\left|_{\mathrm{out}}\left\langle \phi_{f}|\phi_{1}\phi_{2}\right\rangle _{\mathrm{in}}\right|^{2}\nonumber \\
 & = & \left(\prod_{f=1}^{M}\int\frac{d^{3}p_{f}}{\left(2\pi\right)^{3}2E_{f}}\right)\int\frac{d^{3}k_{1}}{\left(2\pi\right)^{3}\sqrt{2E_{k_{1}}}}\frac{d^{3}k_{2}}{\left(2\pi\right)^{3}\sqrt{2E_{k_{2}}}}\frac{d^{3}k_{1}^{\prime}}{\left(2\pi\right)^{3}\sqrt{2E_{k_{1}^{\prime}}}}\frac{d^{3}k_{2}^{\prime}}{\left(2\pi\right)^{3}\sqrt{2E_{k_{2}^{\prime}}}}\nonumber \\
 &  & \times\phi\left(\mathbf{k}_{1}-\mathbf{p}_{1}\right)\phi\left(\mathbf{k}_{2}-\mathbf{p}_{2}\right)\phi^{*}\left(\mathbf{k}_{1}^{\prime}-\mathbf{p}_{1}\right)\phi^{*}\left(\mathbf{k}_{2}^{\prime}-\mathbf{p}_{2}\right)e^{i\mathbf{b}\cdot\left(\mathbf{k}_{2}^{\prime}-\mathbf{k}_{2}\right)}\nonumber \\
 &  & \times\left(2\pi\right)^{4}\delta^{(4)}\left(\sum p_{f}-k_{1}-k_{2}\right)\left(2\pi\right)^{4}\delta^{(4)}\left(\sum p_{f}-k_{1}^{\prime}-k_{2}^{\prime}\right)\nonumber \\
 &  & \times\sum_{s_{1},s_{2}}\mathcal{M}\left(k_{1},s_{1};k_{2},s_{2}\rightarrow\left\{ p_{f},r_{f}\right\} \right)\mathcal{M}^{*}\left(k_{1}^{\prime},s_{1};k_{2}^{\prime},s_{2}\rightarrow\left\{ p_{f},r_{f}\right\} \right)\;,\label{eq:cross-section}
\end{eqnarray}
\end{widetext}
where $s_{i}$ ($i=1,2$) denote the spins of the incoming particles, $r_{f}$ and $p_{f}$ ($f=A,B,C,\cdots$) denote the spins and momenta of the outgoing particles, respectively, and $\mathcal{M}$ denotes the invariant scattering amplitude.
If we are only concerned with the spin of $\Lambda$, we can sum over the spin of the final-state nucleon and leave the spin of $\Lambda$ fixed.
The polarized and total cross sections can be obtained as
\begin{eqnarray}
\frac{d^{2}\sigma_{\mathrm{pol}}}{d^{2}\mathbf{b}} & \equiv & \frac{d^{2}\sigma(r_{\Lambda}=+1)}{d^{2}\mathbf{b}}-\frac{d^{2}\sigma(r_{\Lambda}=-1)}{d^{2}\mathbf{b}}\;,\nonumber \\
\frac{d^{2}\sigma_{\mathrm{tot}}}{d^{2}\mathbf{b}} & \equiv & \frac{d^{2}\sigma(r_{\Lambda}=+1)}{d^{2}\mathbf{b}}+\frac{d^{2}\sigma(r_{\Lambda}=-1)}{d^{2}\mathbf{b}}\;,\label{eq:cross-section-tot}
\end{eqnarray}
respectively. From $d^{2}\sigma_{\mathrm{pol}}/d^{2}\mathbf{b}$ and $d^{2}\sigma_{\mathrm{tot}}/d^{2}\mathbf{b}$ we can obtain the spin polarization $\mathcal{P}_{\Lambda}(\mathbf{b})$ by taking the ratio of the two quantities.
In this paper, we assume that $\alpha$ is much smaller than the nucleon mass, $\alpha\ll m_N$, and thus calculate the polarized cross section and subsequently the polarization to the leading order in $\alpha$.

3. {\it Spin-dependent cross sections for $NN\rightarrow N\Lambda K$ near or above threshold}.
We consider $NN$ collisions at energies right at, or not much above, the $\Lambda$ production threshold.

{\it Near-threshold approximation}.
When the collision energy is only slightly larger than the threshold of the process $NN\rightarrow N\Lambda K$, the momenta of the outgoing particles, $\mathbf{p}_f$ for $f=N, \Lambda , K$, are much smaller than their masses. Therefore, the terms proportional to $\mathbf{p}_f$ are of higher order in the cross section integral and can be set to zero; this is called near-threshold approximation (NTA).
In the NTA, the scattering amplitude for $pp\rightarrow p\Lambda K^{+}$
can be put into the form
\begin{widetext}
\begin{eqnarray}
 &  & i\mathcal{M}_{{\rm pp}}\left(k_{1},s_{1};k_{2},s_{2}\rightarrow p_{N},r_{N};p_{\Lambda},r_{\Lambda};p_{K}\right)\nonumber \\
 &  & =\frac{1}{2F_{0}^{3}}\left\{ A_{1}^{pp}\left[\overline{u}(p_{N},r_{N})\gamma_{5}u_{p}(k_{1},s_{1})\overline{u}(p_{\Lambda},r_{\Lambda})u_{p}(k_{2},s_{2})-\overline{u}(p_{N},r_{N})\gamma_{5}u_{p}(k_{2},s_{2})\overline{u}(p_{\Lambda},r_{\Lambda})u_{p}(k_{1},s_{1})\right]\right.\nonumber \\
 &  & \left.+A_{2}^{pp}\left[\overline{u}(p_{\Lambda},r_{\Lambda})\gamma_{5}u_{p}(k_{1},s_{1})\overline{u}(p_{N},r_{N})u_{p}(k_{2},s_{2})-\overline{u}(p_{\Lambda},r_{\Lambda})\gamma_{5}u_{p}(k_{2},s_{2})\overline{u}(p_{N},r_{N})u_{p}(k_{1},s_{1})\right]\right\} \;,\label{eq:M-pp}
\end{eqnarray}
\end{widetext}
with the coefficients $A_{1}^{pp}$ and $A_{2}^{pp}$ given in Eqs. (\ref{eq:App-1}) and (\ref{eq:App-2}) in the Supplementary Material. As a result of the NTA, the Dirac structure in Eq.~(\ref{eq:M-pp}) comprises only $\overline{u}\gamma_{5}u$ and $\overline{u}u$, but not $\overline{u}\gamma^{\mu}u$, since $\overline{u}p_{\mu}\gamma^{\mu}u$ can be approximated as $\overline{u}p_{0}\gamma^{0}u=p^{0}\overline{u}u$ due to $\gamma^{0}u(\mathbf{p})=u(\mathbf{p})$, and we can also approximate $E_{k_{1}}\approx E_{k_{2}}\approx E_{p} \approx (m_{N}+m_{\Lambda}+m_{K})/2$ in Eq.~(\ref{eq:M-pp}).


In order to obtain the explicit form of the spin-dependent cross section, we choose the $y$-direction as the spin quantization direction.
According to the scattering amplitude, the polarized cross section for $pp\rightarrow p\Lambda K^{+}$ can be obtained by substituting Eq.~(\ref{eq:M-pp}) into Eq.~(\ref{eq:cross-section}) and summing over the spin of the final-state proton,
\begin{align}
\frac{d\sigma_{\mathrm{pol}}(pp\rightarrow p\Lambda K^{+})}{d\mathbf{b}}= & \frac{1}{2}\alpha^{2}\mathbf{e}_{x}\cdot\mathbf{b}\,e^{-\alpha^{2}\mathbf{b}^{2}/4}\sqrt{E_{p}^{2}-m_{N}^{2}}\nonumber \\
 & \times C_{\mathrm{pol}}(pp\rightarrow p\Lambda K^{+})\,I_{\mathrm{space}}\;,\label{eq:pp-pol}
\end{align}
where $\mathbf{e}_{x}$ is the basis vector along the $x$-axis, $I_{\mathrm{space}}$ is the constant momentum integral given in Eq.~(\ref{eq:I-space}) in the Supplementary Material, and the constant $C_{\mathrm{pol}}(pp\rightarrow p\Lambda K^{+})$ takes the form
\begin{align}
 & C_{\mathrm{pol}}(pp\rightarrow p\Lambda K^{+})\nonumber \\
& =  4m_{N}m_{\Lambda}\left[-\left(A_{1}^{pp}\right)^{2}+3\left(A_{2}^{pp}\right)^{2}+2A_{1}^{pp}A_{2}^{pp}\right]\;.\label{eq:cpp-pol}
\end{align}
The details of the derivation of Eq.~(\ref{eq:pp-pol}) are given in Section \ref{sec:cross-section-integration} of the Supplementary Material. The total cross section for $pp\rightarrow p\Lambda K^{+}$ can be obtained similarly as
\begin{align}
\frac{d^{2}\sigma_{\mathrm{tot}}(pp\rightarrow p\Lambda K^{+})}{d^{2}\mathbf{b}}= & e^{-\frac{1}{4}\alpha^{2}\mathbf{b}^{2}}C_{\mathrm{tot}}(pp\rightarrow p\Lambda K^{+})\nonumber \\
 & \times(E_{p}^{2}-m_{N}^{2})\,I_{\mathrm{space}}\;,\label{eq:pp-tot}
\end{align}
where
\begin{align}
 & C_{\mathrm{tot}}(pp\rightarrow p\Lambda K^{+})\nonumber \\
& =  4m_{N}m_{\Lambda}\left[3\left(A_{1}^{pp}\right)^{2}+3\left(A_{2}^{pp}\right)^{2}+2A_{1}^{pp}A_{2}^{pp}\right]\;.\label{eq:cpp-tot}
\end{align}

In the NTA, the scattering amplitude for $pn\rightarrow p\Lambda K^{0}$ can be written as
\begin{align}
 & i\mathcal{M}_{{\rm pn}}\left(k_{1},s_{1};k_{2},s_{2}\rightarrow p_{N},r_{N};p_{\Lambda},r_{\Lambda};p_{K}\right)\nonumber \\
= & \frac{1}{2F_{0}^{3}}\left\{ A_{1}^{pn}\overline{u}(p_{N},r_{N})\gamma_{5}u_{p}(k_{1},s_{1})\overline{u}(p_{\Lambda},r_{\Lambda})u_{n}(k_{2},s_{2})\right.\nonumber \\
 & +A_{2}^{pn}\overline{u}(p_{N},r_{N})\gamma_{5}u_{n}(k_{2},s_{2})\overline{u}(p_{\Lambda},r_{\Lambda})u_{p}(k_{1},s_{1})\nonumber \\
 & +A_{3}^{pn}\overline{u}(p_{\Lambda},r_{\Lambda})\gamma_{5}u_{p}(k_{1},s_{1})\overline{u}(p_{N},r_{N})u_{n}(k_{2},s_{2})\nonumber \\
 & \left.+A_{4}^{pn}\overline{u}(p_{\Lambda},r_{\Lambda})\gamma_{5}u_{n}(k_{2},s_{2})\overline{u}(p_{N},r_{N})u_{p}(k_{1},s_{1})\right\} \;,\label{eq:M-pn}
\end{align}
where the coefficients $A_{i}^{pn}$ ($i=1,\cdots,4$) are given in Eqs.~(\ref{eq:Apn-1})--(\ref{eq:Apn-4}) in the Supplementary Material.

The polarized and total cross sections of $pn\rightarrow p\Lambda K^{0}$ have the same form as Eqs.~(\ref{eq:cpp-pol}) and (\ref{eq:pp-tot}), respectively, except that $pp\rightarrow p\Lambda K^{+}$ is replaced by $pn\rightarrow p\Lambda K^{0}$.
Here the coefficients $C_{\mathrm{pol}}$ and $C_{\mathrm{tot}}$ are given by
\begin{align}
C_{\mathrm{pol}}(pn\rightarrow p\Lambda K^{0})&= 4m_{N}m_{\Lambda}\left[A_{1}^{pn}A_{2}^{pn}+\left(A_{3}^{pn}\right)^{2}\right.\nonumber \\
 & +\left(A_{4}^{pn}\right)^{2}-A_{3}^{pn}A_{4}^{pn}\nonumber \\
 & \left.+A_{1}^{pn}A_{3}^{pn}+A_{2}^{pn}A_{4}^{pn}\right],\label{eq:cpn-pol}\\
C_{\mathrm{tot}}(pn\rightarrow p\Lambda K^{0})&=  4m_{N}m_{\Lambda}\left[\left(A_{1}^{pn}\right)^{2}+\left(A_{2}^{pn}\right)^{2}\right.\nonumber \\
 & +\left(A_{3}^{pn}\right)^{2}+\left(A_{4}^{pn}\right)^{2}\nonumber \\
 & -A_{1}^{pn}A_{2}^{pn}-A_{3}^{pn}A_{4}^{pn}\nonumber \\
 & +A_{1}^{pn}A_{3}^{pn}+A_{2}^{pn}A_{4}^{pn}\Big].\label{eq:cpn-tot}
\end{align}

Since we considered the near-threshold limit, where all final-state particles are at rest, the momentum-space integration $I_{\mathrm{space}}$ is a constant independent of the scattering amplitude.
Therefore, $I_{\mathrm{space}}$ does not need to be calculated because we are only interested in the ratio of the polarized to total cross sections instead of their absolute values.

The cross sections of the other two processes $pn\rightarrow n\Lambda K^{+}$ and $nn\rightarrow n\Lambda K^{0}$ are exactly the same as those of $pn\rightarrow p\Lambda K^{0}$ and $pp\rightarrow p\Lambda K^{+}$, respectively, because of the isospin symmetry of the ChPT Lagrangian.
Note that Eqs.~(\ref{eq:pp-pol}), (\ref{eq:pp-tot}), and the corresponding cross sections for $pn\rightarrow p\Lambda K^{0}$ are valid at the collision energy right above the threshold and do not depend on the energy of the incident nucleons and the momenta of the final-state particles.

{\it The scattering cross section at higher collision energies}.
We now consider the process $NN\rightarrow N\Lambda K$ at collision energies higher than the threshold energy for $\Lambda$ production.
In this case, we now have non-vanishing three-momenta $\mathbf{p}_{N}$, $\mathbf{p}_{\Lambda}$, $\mathbf{p}_{K}$, but still  retain only the leading-order contribution in $\alpha$.

The scattering amplitudes in Eqs.~(\ref{eq:M-pp}) and (\ref{eq:M-pn}) can be put into the more general forms shown in Eqs.~(\ref{eq:M-pp-precise}) and (\ref{eq:M-pn-precise}) in the Supplementary Material, from which we can obtain the polarized and total cross sections of $pp\rightarrow p\Lambda K^{+}$ and $pn\rightarrow p\Lambda K^{0}$.


Since we only consider the leading-order contribution in $\alpha$, we only keep the $\mathcal{O}(\delta\mathbf{k})$ terms in the polarized cross section and neglect these linear terms in $\delta\mathbf{k}$ in the total cross section.
As the scattering amplitude is now a function of momenta, the integration in Eq.~(\ref{eq:I-space}) is no longer constant as before, so the polarized and total cross sections in Eq.~(\ref{eq:cross-section-tot}) can be put into the forms shown in Eqs.~(\ref{eq:cross-section-pol-1}) and (\ref{eq:cross-section-tot-1}) (the detailed derivation is in Section \ref{sec:cross-section-integration} in the Supplementary Material) up to leading order in $\alpha$.
As shown in Eq.~(\ref{wave-packet-momenta}), the effect of the cross-section integrals over wave-packet momenta $k_1$, $k_1^\prime$, $k_2$, $k_2^\prime$ at the leading order in $\alpha$ is that these momenta are shifted by $\pm i\alpha^{2}\mathbf{b}/4$.

Although $\mathbf{p}_{N},\mathbf{p}_{\Lambda},\mathbf{p}_{K}$ are no longer assumed to vanish, we will still restrict our calculations to collision energies less than 3 GeV, because ChPT is only valid at low energies.

\begin{figure}
\includegraphics[scale=0.3]{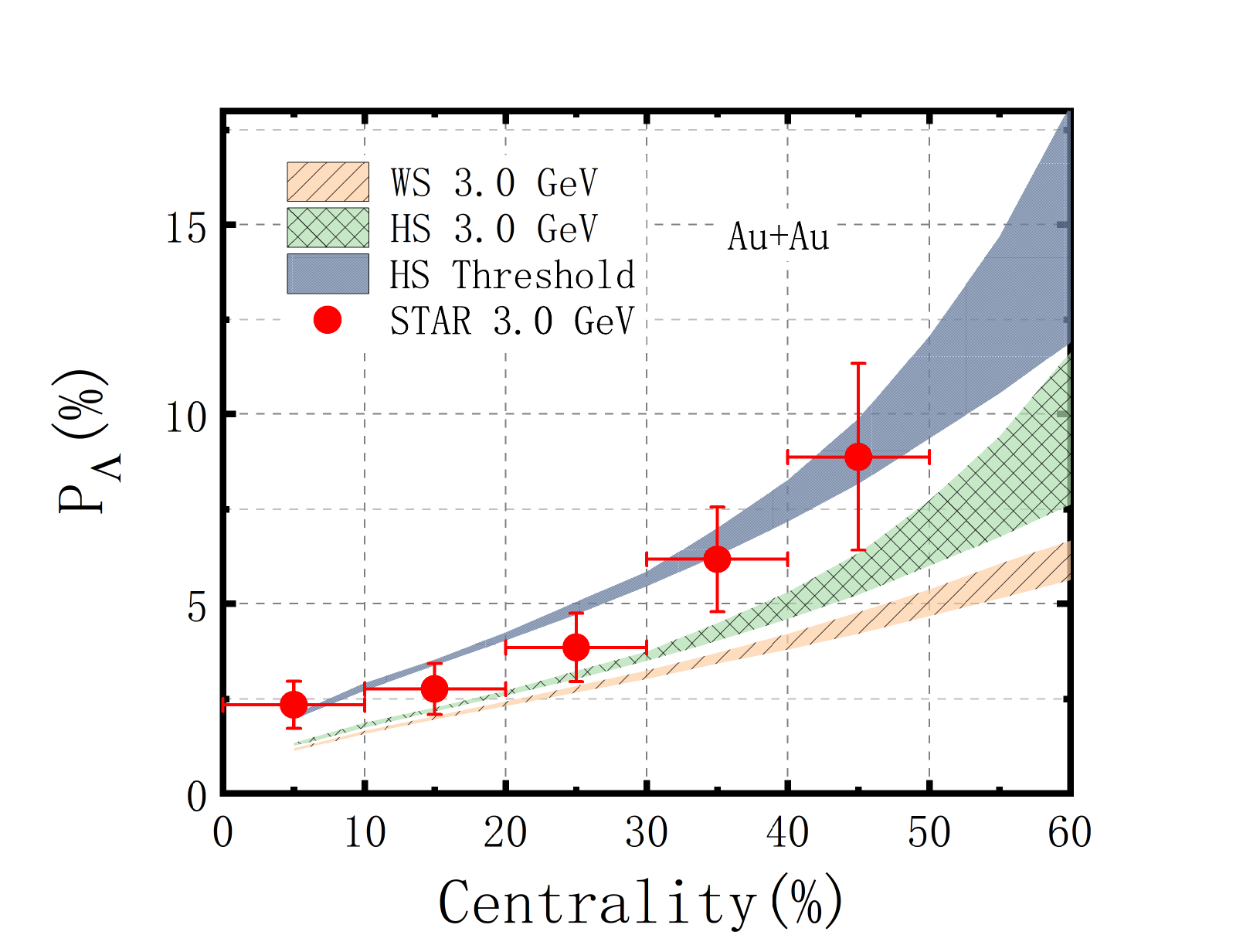} \includegraphics[scale=0.3]{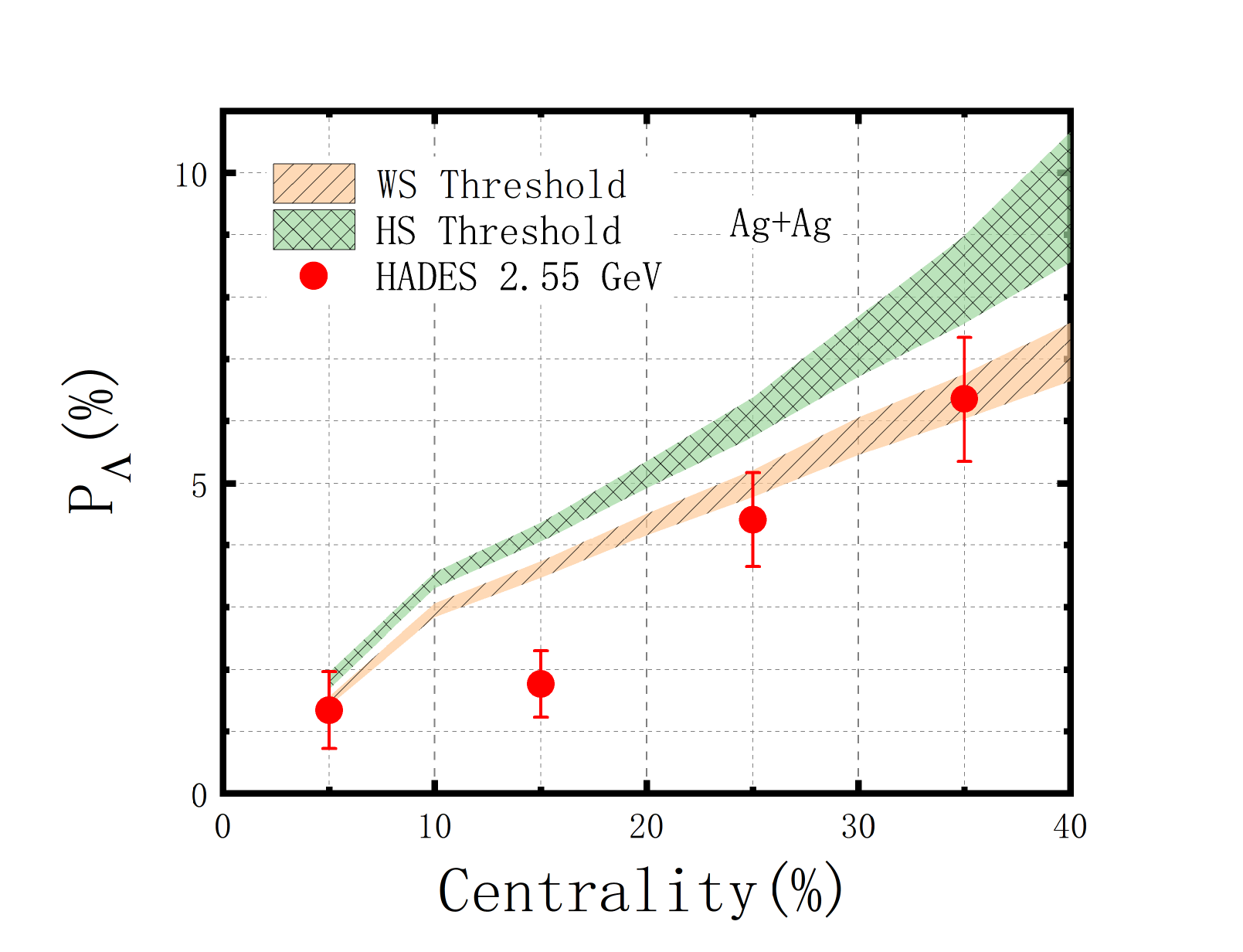}
\caption{The results for the global $\Lambda$ polarization for the hard sphere (HS) and Woods-Saxon (WS) models as functions of centrality at 3 GeV in Au+Au collisions (upper panel) and at 2.55 GeV in Ag+Ag collisions (lower panel).
In the upper panel the red circles are experimental data by the STAR collaboration \citep{STAR:2021beb}, while in the lower panel they are data by the HADES collaboration \citep{HADES:2022enx}.
\label{fig:polarization-results}}
\end{figure}

4. {\it Numerical results}.
With the polarized and total cross section for $NN\rightarrow N\Lambda K$ derived in the above section, we can evaluate the spin polarization of $\Lambda$ hyperons in Au+Au and Ag+Ag collisions.
In this section, we will calculate and compare the results with and without the NTA.
We consider the collision of two Au nuclei (labeled nucleus 1 and 2) located at $x=\mp b_{0}/2$ moving along the $\pm z$-axis.
The orbital angular momentum points along the $y$-axis, which can be determined by the vector product of the impact parameter (pointing from the transverse position of nucleus 1 to nucleus 2) and the momentum of nucleus 2. The spin quantization direction is chosen to be the $y$-axis.

In order to determine the global $\Lambda$ polarization, we have to sum up all individual $NN$ scattering processes in a heavy-ion collision. We will consider both the hard-sphere (HS) and Woods-Saxon (WS) models for the distribution of nucleons inside a nucleus.
The polarization of $\Lambda$ hyperons can be obtained as $\mathcal{P}_{\Lambda}=\mathcal{N}_{\mathrm{pol}}/\mathcal{N}_{\mathrm{tot}}$, where the binary collision numbers from polarized and total cross sections can be calculated as
\begin{align}
\mathcal{N}_{\mathrm{pol}/\mathrm{tot}}= & \sum_{N_{1},N_{2}}\int d^{3}\mathbf{r}_{1}d^{3}\mathbf{r}_{2}f_{N_{1}}(\mathbf{r}_{1})f_{N_{2}}(\mathbf{r}_{2})\nonumber \\
 & \times\frac{d^{2}\sigma_{\mathrm{pol}/\mathrm{tot}}}{d^{2}\mathbf{b}}(N_{1}N_{2}\rightarrow N\Lambda K)\;.\label{eq:Lambda-polarization}
\end{align}
Here $f_{N_{1}}(\mathbf{r}_{1})$ and $f_{N_{2}}(\mathbf{r}_{2})$ ($N_{1},N_{2}=p,n$) are the nucleon number densities in the two colliding nuclei at positions $\mathbf{r}_{1}$ and $\mathbf{r}_{2}$ relative to the centers of the nuclei, respectively, and $\mathbf{b}\equiv\mathbf{r}_{2}-\mathbf{r}_{1}+b_{0}\mathbf{e}_{x}$ is the distance between two colliding nucleons in the transverse plane.
When calculating the polarization via Eq.~(\ref{eq:Lambda-polarization}), we neglect the effect of the Fermi motion of the nucleons inside the nuclei.
In principle, the latter is already taken into account due to the momentum smearing of the wave packet (\ref{eq:wavepacket}).
Choosing $\alpha \sim 1/$fm, this smearing is of the order of the Fermi momentum, i.e., $\sim 200$ MeV.

The results for the global $\Lambda$ polarization as functions of centrality in Au+Au collisions at 3 GeV and in Ag+Ag collisions at 2.55 GeV are shown in Fig.~\ref{fig:polarization-results}.
In the upper panel, the shaded bands are the results for the HS model at the threshold energy (2.55 GeV), the HS model at 3 GeV, and the WS model at 3 GeV, respectively. In the lower panel, the results for the HS and WS models at the threshold energy are also shown as shaded bands. We use Table V of Ref.~\citep{Staudenmaier:2020xqr} to convert the centrality to the impact parameter in low-energy Ag+Ag collisions. In both panels, the lower (upper) boundary of each band corresponds to $\alpha=$1.0/fm (2.0/fm).
We observe that the behavior of the global $\Lambda$ polarization is qualitatively similar for the WS and HS models, but the results for the WS model are smaller than those of the HS model, especially in the peripheral region.
Another observation is that the results of the WS model are lower than the STAR data at 3 GeV while they are a little higher than the HADES data at the threshold energy.
This implies that when the energy is above the threshold, the contribution from binary collisions seems to be not enough and multiple or many-body collisions seem to be necessary to account for the data.
However, for collisions right at the threshold energy, the model results overestimate the contribution from binary collisions since by a 50\% chance the collision energies are lower than the binary threshold in $NN$ scattering of two wave packets.
We also calculated the collision-energy dependence of the global $\Lambda$ polarization, which has a decreasing trend consistent with data.


Since the spin quantization direction along the $y$-axis remains unchanged under a boost along the $z$-direction, our CM-frame result can be directly compared with the fixed-target experimental data.

5. {\it Conclusions}.
We calculate the global spin polarization of $\Lambda$ hyperons in Au+Au and Ag+Ag collisions at energies near (or slightly above) the $\Lambda$ production threshold. The essential processes are $NN\rightarrow N\Lambda K$.
The spin-dependent cross sections for these processes are derived in the framework of nonlocal collisions and chiral perturbation theory at the leading order in the respective power-counting scheme.
In nonlocal collisions, incident particles are treated as wave packets.
At the production threshold energy in nucleon-nucleon collisions, by employing the narrow wave-packet and near-threshold approximations, analytical formula can be derived for the spin-dependent cross sections and therefore the global spin polarization of $\Lambda$ hyperons.
Then we extend the calculation by considering collisions at 3 GeV a little above the $\Lambda$ threshold without the near-threshold approximation.
In the calculation, we use the hard-sphere and Woods-Saxon models for the nucleon number distributions.
The numerical results agree with the experimental data for Au+Au collisions at 3 GeV by the STAR collaboration and Ag+Ag collisions at 2.55 GeV by the HADES collaboration.
This shows that the near-threshold approximation works well in the collision-energy range $2.55\sim 3.0$ GeV and provides strong evidence for nonlocal $NN$ collisions as a possible mechanism to explain the measured global spin polarization of hyperons in low-energy heavy-ion collisions.

\textit{Acknowledgements}. The authors thank S.~Pu, X.-N.~Wang and C.~Yi for insightful discussion. W.-B.~Dong and Y.-L.~Yin thank D.H.~Rischke for local support at Goethe University Frankfurt, where part of this work was done, and acknowledge support by the China Scholarship Council. W.-B.~Dong, Y.-L.~Yin, and Q.~Wang are supported in part by the National Natural Science Foundation of China under the grant No.~12135011. The work of D.H.~Rischke was supported in part by the Deutsche Forschungsgemeinschaft (DFG, German Research Foundation) through the Collaborative Research Center CRC-TR 211 ``Strong-interaction matter under extreme conditions'' -- project number 315477589-TRR 211.



\setcounter{section}{0}
\setcounter{figure}{0}
\setcounter{equation}{0}

\renewcommand{\theequation}{A\arabic{equation}}
\renewcommand{\thefigure}{A\arabic{figure}}
\renewcommand{\thesection}{S\arabic{section}}

\begin{widetext}

\vspace{2cm}
\centerline{\bf Supplementary Material}

\section{Coefficients in amplitudes for $pp\rightarrow p\Lambda K^{+}$ and
$pn\rightarrow p\Lambda K^{0}$ \label{sec:coefficients-amp}}

The Feynman diagrams for $pp\rightarrow p\Lambda K^{+}$ and $pn\rightarrow p\Lambda K^{0}$
are shown in Figs. \ref{fig:pp-diagrams} and \ref{fig:pn-diagrams}.

The coefficients in  Eq. (\ref{eq:M-pp}) for $pp\rightarrow p\Lambda K^{+}$ are
\begin{eqnarray}
A_{1}^{pp} & = & 2m_{N}\frac{1}{2\sqrt{3}}\left\{ \left(D-3F\right)\frac{1}{m_{N}^{2}-m_{N}\left(m_{\Lambda}+m_{K}\right)-m_{\eta}^{2}}\left[\frac{3}{4}\left(2m_{K}+m_{\Lambda}-m_{N}\right)\right.\right.\nonumber \\
 &  & \left.+\frac{1}{6}\left(D+3F\right)\left(D-3F\right)\frac{m_{K}\left(m_{K}+m_{\Lambda}-m_{N}\right)}{m_{\Lambda}+m_{K}+m_{N}}-\frac{1}{3}D\left(D+3F\right)m_{K}\right]\nonumber \\
 &  & -\left(D+F\right)\frac{1}{m_{N}^{2}-m_{N}\left(m_{\Lambda}+m_{K}\right)-m_{\pi}^{2}}\left[\frac{3}{4}\left(2m_{K}+m_{\Lambda}-m_{N}\right)\right.\nonumber \\
 &  & \left.\left.-\frac{1}{2}\left(D+3F\right)\left(D+F\right)\frac{m_{K}\left(m_{K}+m_{\Lambda}-m_{N}\right)}{m_{\Lambda}+m_{K}+m_{N}}+D\left(D-F\right)\frac{m_{K}\left(m_{\Lambda}+m_{N}\right)\left(m_{K}+m_{\Lambda}-m_{N}\right)}{m_{N}^{2}-m_{\Sigma}^{2}-\left(m_{N}+m_{\Lambda}\right)m_{K}}\right]\right\} ,\label{eq:App-1}\\
A_{2}^{pp} & = & -\left(m_{N}+m_{\Lambda}\right)\frac{1}{2\sqrt{3}}(D+3F)\frac{1}{m_{N}^{2}-m_{\Lambda}\left(m_{N}+m_{K}\right)-m_{K}^{2}}\nonumber \\
 &  & \times\left[2m_{K}+\frac{1}{2}\left(D-F\right)^{2}\frac{m_{K}\left[\left(m_{N}+m_{\Sigma}\right)\left(m_{\Lambda}-m_{N}\right)+m_{K}\left(m_{N}+m_{\Lambda}\right)\right]}{m_{N}^{2}-m_{\Sigma}^{2}-\left(m_{N}+m_{\Lambda}\right)m_{K}}-\frac{1}{6}\left(D+3F\right)^{2}m_{K}\right],\label{eq:App-2}
\end{eqnarray}
where we have assumed
the same mass for each isospin multiplet, i.e., $m_{p}=m_{n}\equiv m_{N}$,
$m_{\Sigma^{0}}=m_{\Sigma^{+}}=m_{\Sigma^{-}}\equiv m_{\Sigma}$,
$m_{\pi^{\pm}}=m_{\pi^{0}}\equiv m_{\pi}$, and $m_{K^{\pm}}=m_{K^{0}(\bar{K^{0}})}\equiv m_{K}$.

The coefficients in Eq. (\ref{eq:M-pn}) for $pn\rightarrow p\Lambda K^{0}$ are

\begin{align}
A_{1}^{pn} & =\frac{1}{2\sqrt{3}}\left(2m_{N}\right)\left\{ \left(D-3F\right)\frac{1}{m_{N}^{2}-m_{N}\left(m_{\Lambda}+m_{K}\right)-m_{\eta}^{2}}\right.\nonumber \\
 & \times\left[\frac{3}{4}\left(2m_{K}+m_{\Lambda}-m_{N}\right)+\frac{1}{6}\left(D+3F\right)\left(D-3F\right)m_{K}\frac{m_{K}+m_{\Lambda}-m_{N}}{m_{K}+m_{\Lambda}+m_{N}}-\frac{1}{3}D\left(D+3F\right)m_{K}\right]\nonumber \\
 & +\left(D+F\right)\frac{1}{m_{N}^{2}-m_{N}\left(m_{\Lambda}+m_{K}\right)-m_{\pi}^{2}}\left[\frac{3}{4}\left(2m_{K}+m_{\Lambda}-m_{N}\right)\right.\nonumber \\
 & \left.\left.-\frac{1}{2}\left(D+3F\right)\left(D+F\right)m_{K}\frac{m_{K}+m_{\Lambda}-m_{N}}{m_{K}+m_{\Lambda}+m_{N}}+D\left(D-F\right)\frac{m_{K}\left(m_{\Lambda}+m_{N}\right)\left(m_{K}+m_{\Lambda}-m_{N}\right)}{m_{N}^{2}-m_{\Sigma}^{2}-\left(m_{N}+m_{\Lambda}\right)m_{K}}\right]\right\} ,\label{eq:Apn-1}
\end{align}
\begin{align}
A_{2}^{pn} & =\frac{1}{2}\left(D+F\right)\left(2m_{N}\right)\frac{1}{m_{N}^{2}-m_{N}\left(m_{\Lambda}+m_{K}\right)-m_{\pi}^{2}}\left[\frac{\sqrt{3}}{2}\left(2m_{K}+m_{\Lambda}-m_{N}\right)\right.\nonumber \\
 & \left.-\frac{1}{\sqrt{3}}\left(D+3F\right)\left(D+F\right)m_{K}\frac{m_{K}+m_{\Lambda}-m_{N}}{m_{K}+m_{\Lambda}+m_{N}}+\frac{2}{\sqrt{3}}D\left(D-F\right)\frac{m_{K}\left(m_{\Lambda}+m_{N}\right)\left(m_{K}+m_{\Lambda}-m_{N}\right)}{m_{N}^{2}-m_{\Sigma}^{2}-\left(m_{N}+m_{\Lambda}\right)m_{K}}\right],
\end{align}
\begin{align}
A_{3}^{pn} & =-\frac{1}{2\sqrt{3}}\left(D+3F\right)\left(m_{\Lambda}+m_{N}\right)\frac{1}{m_{N}^{2}-m_{\Lambda}\left(m_{N}+m_{K}\right)-m_{K}^{2}}\nonumber \\
 & \times\left[m_{K}-\frac{1}{6}\left(D+3F\right)^{2}m_{K}-\frac{1}{2}\left(D-F\right)^{2}\frac{m_{K}\left[\left(m_{N}+m_{\Sigma}\right)\left(m_{\Lambda}-m_{N}\right)+m_{K}\left(m_{N}+m_{\Lambda}\right)\right]}{m_{N}^{2}-m_{\Sigma}^{2}-\left(m_{N}+m_{\Lambda}\right)m_{K}}\right],
\end{align}
\begin{align}
A_{4}^{pn} & =\frac{1}{2\sqrt{3}}\left(D+3F\right)\left(m_{\Lambda}+m_{N}\right)\frac{1}{m_{N}^{2}-m_{\Lambda}\left(m_{N}+m_{K}\right)-m_{K}^{2}},\nonumber \\
 & \times\left[m_{K}+\left(D-F\right)^{2}\frac{m_{K}\left[\left(m_{N}+m_{\Sigma}\right)\left(m_{\Lambda}-m_{N}\right)+m_{K}\left(m_{N}+m_{\Lambda}\right)\right]}{m_{N}^{2}-m_{\Sigma}^{2}-\left(m_{N}+m_{\Lambda}\right)m_{K}}\right].\label{eq:Apn-4}
\end{align}

\begin{figure}
\begin{centering}
\includegraphics[scale=0.6]{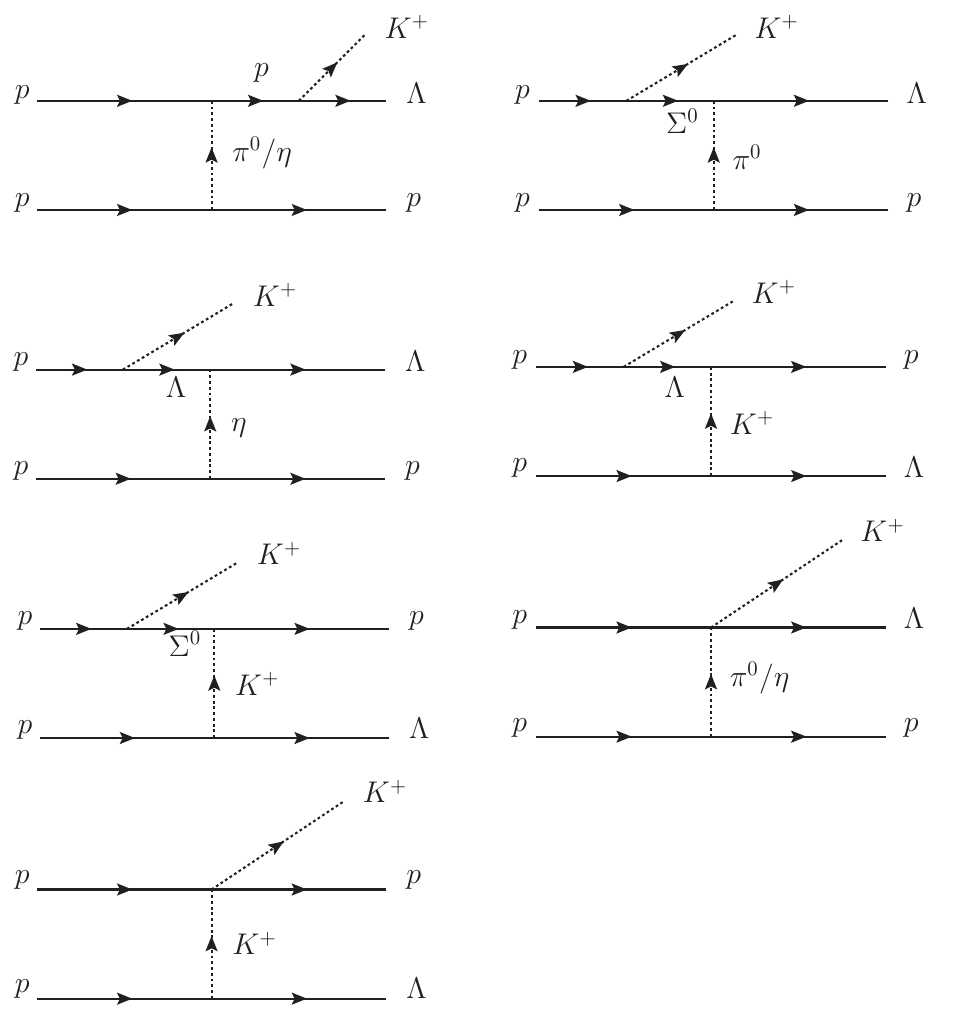}
\par\end{centering}
\caption{Feynman diagrams for the process $pp\rightarrow pK^{+}\Lambda$. The solid lines represent baryons while dashed lines represent pseudoscalar mesons. \label{fig:pp-diagrams}}
\end{figure}

\begin{figure}
\begin{centering}
\includegraphics[scale=0.5]{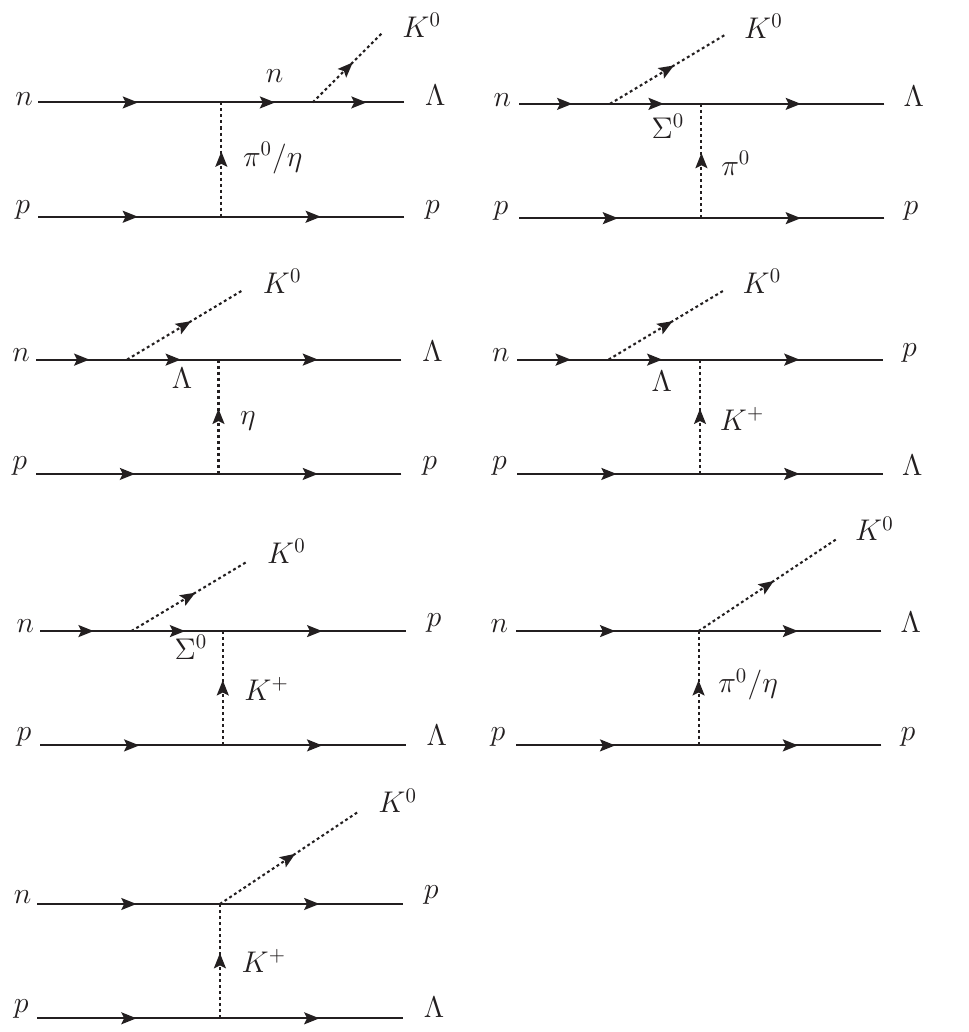}
\includegraphics[scale=0.5]{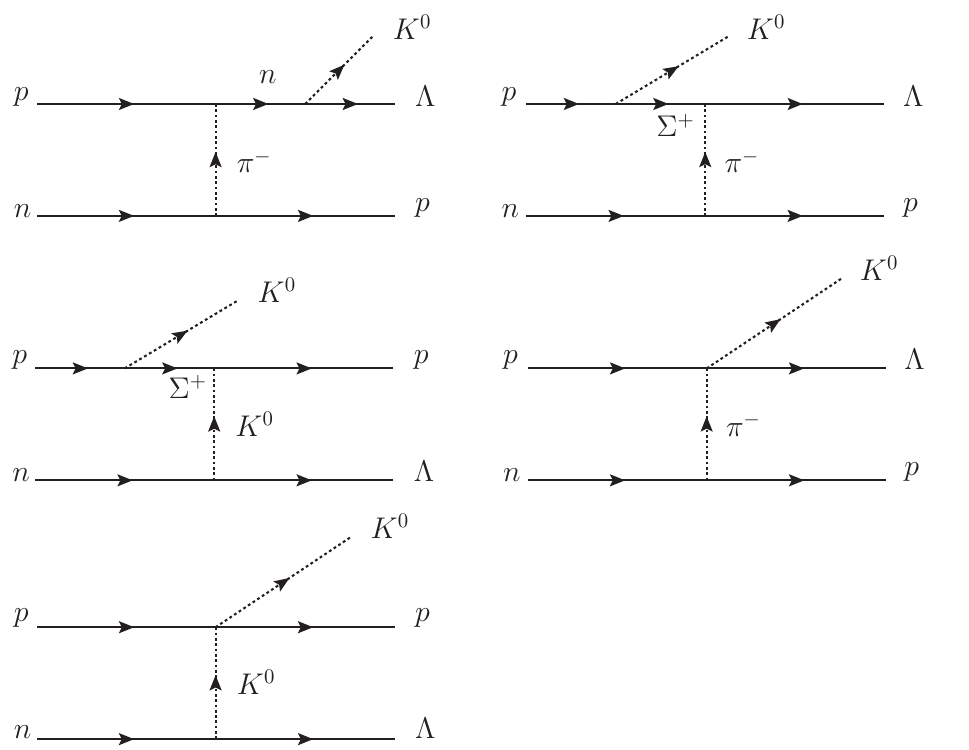}
\par\end{centering}
\caption{Feynman diagrams for $pn\rightarrow pK^{0}\Lambda$. The solid lines represent baryons while dashed lines represent pseudoscalar mesons. \label{fig:pn-diagrams}}
\end{figure}

\section{Cross section and integration \label{sec:cross-section-integration}}

At the leading order in $\alpha$, the momentum integral $I_{\mathrm{space}}$ in Eqs.~(\ref{eq:pp-pol}) and (\ref{eq:pp-tot}) is given by
\begin{eqnarray}
I_{\mathrm{space}} & \equiv & \frac{1}{F_{0}^{6}}\int\frac{d^{3}p_{N}}{\left(2\pi\right)^{3}2E_{N}}\frac{d^{3}p_{K}}{\left(2\pi\right)^{3}2E_{K}}\frac{d^{3}p_{\Lambda}}{\left(2\pi\right)^{3}2E_{\Lambda}}\sum_{s_{1},s_{2}}\int\frac{d^{3}K_{1}}{\left(2\pi\right)^{3}2E_{p}}\frac{d^{3}K_{2}d^{3}\delta k_{2}}{\left(2\pi\right)^{6}2E_{p}}\nonumber \\
 &  & \times\frac{\left(8\pi\right)^{3}}{\alpha^{6}}\exp\left[-\frac{2\left(\mathbf{K}_{1}-\mathbf{p}_{1}\right)^{2}+2\left(\mathbf{K}_{2}-\mathbf{p}_{2}\right)^{2}+\left(\delta\mathbf{k}_{2}+\frac{1}{2}i\alpha^{2}\mathbf{b}\right)^{2}}{\alpha^{2}}\right]\nonumber \\
 &  & \times\left(2\pi\right)\delta\left(\delta k_{1}^{0}+\delta k_{2}^{0}\right)\left(2\pi\right)^{4}\delta^{(4)}\left(p_{N}+p_{K}+p_{\Lambda}-K_{1}-K_{2}\right).\label{eq:I-space}
\end{eqnarray}
Here, the wave-packet function part in Eq.~(\ref{eq:cross-section}) can be re-expressed in terms of $\mathbf{K}_{1}\equiv\left(\mathbf{k}_{1}+\mathbf{k}_{1}^{\prime}\right)/2$,
$\mathbf{K}_{2}\equiv\left(\mathbf{k}_{2}+\mathbf{k}_{2}^{\prime}\right)/2$,
$\delta\mathbf{k}_{1}\equiv\mathbf{k}_{1}-\mathbf{k}_{1}^{\prime}$,
and $\delta\mathbf{k}_{2}\equiv\mathbf{k}_{2}-\mathbf{k}_{2}^{\prime}$.
Note that the momentum differences $\mathbf{K}_{1}-\mathbf{p}_{1}$,
$\mathbf{K}_{2}-\mathbf{p}_{2}$, $\delta\mathbf{k}_{1}$, and $\delta\mathbf{k}_{2}$
are all of order $\mathcal{O}(\alpha)$. In the expansion in powers of $\alpha$,
the leading-order terms in $\left(d\sigma/d\mathbf{b}\right)_{\mathrm{pol}}$
are all proportional to $\delta\mathbf{k}_{1}$ and $\delta\mathbf{k}_{2}$,
so to $\mathcal{O}(\alpha)$ we may approximate $\mathbf{K}_{1}\approx\mathbf{p}_{1}$ and $\mathbf{K}_{2}\approx\mathbf{p}_{2}$.

The derivation of Eq.~(\ref{eq:I-space}) is given as follows.
In Eq.~(\ref{eq:pp-pol}), the integral function is proportional to $\delta\mathbf{k}_{2,x}$,
so the integration can be simplified as
\begin{eqnarray}
 &  & \frac{1}{F_{0}^{6}}\int\frac{d^{3}p_{N}}{\left(2\pi\right)^{3}2E_{N}}\frac{d^{3}p_{K}}{\left(2\pi\right)^{3}2E_{K}}\frac{d^{3}p_{\Lambda}}{\left(2\pi\right)^{3}2E_{\Lambda}}\sum_{s_{1},s_{2}}\int\frac{d^{3}K_{1}d^{3}\delta k_{1}}{\left(2\pi\right)^{6}2E_{p}}\frac{d^{3}K_{2}d^{3}\delta k_{2}}{\left(2\pi\right)^{6}2E_{p}}\nonumber \\
 &  & \times\frac{\left(8\pi\right)^{3}}{\alpha^{6}}\exp\left[-\frac{2\left(\mathbf{K}_{1}-\mathbf{p}_{1}\right)^{2}+2\left(\mathbf{K}_{2}-\mathbf{p}_{2}\right)^{2}+\frac{1}{2}\delta\mathbf{k}_{1}^{2}+\frac{1}{2}\delta\mathbf{k}_{2}^{2}}{\alpha^{2}}\right]e^{-i\mathbf{b}\cdot\delta\mathbf{k}_{2}}\nonumber \\
 &  & \times\left(2\pi\right)^{4}\delta^{(4)}\left(\delta k_{1}+\delta k_{2}\right)\left(2\pi\right)^{4}\delta^{(4)}\left(p_{N}+p_{K}+p_{\Lambda}-K_{1}-K_{2}\right)i\delta\mathbf{k}_{2,x}\nonumber \\
 & = & \frac{1}{F_{0}^{6}}\int\frac{d^{3}p_{N}}{\left(2\pi\right)^{3}2E_{N}}\frac{d^{3}p_{K}}{\left(2\pi\right)^{3}2E_{K}}\frac{d^{3}p_{\Lambda}}{\left(2\pi\right)^{3}2E_{\Lambda}}\sum_{s_{1},s_{2}}\int\frac{d^{3}K_{1}}{\left(2\pi\right)^{3}2E_{p}}\frac{d^{3}K_{2}d^{3}\delta k_{2}}{\left(2\pi\right)^{6}2E_{p}}\nonumber \\
 &  & \times\frac{\left(8\pi\right)^{3}}{\alpha^{6}}\exp\left[-\frac{2\left(\mathbf{K}_{1}-\mathbf{p}_{1}\right)^{2}+2\left(\mathbf{K}_{2}-\mathbf{p}_{2}\right)^{2}}{\alpha^{2}}-\frac{1}{\alpha^{2}}\left(\delta\mathbf{k}_{2}+\frac{1}{2}i\alpha^{2}\mathbf{b}\right)^{2}-\frac{1}{4}\alpha^{2}\mathbf{b}^{2}\right]\nonumber \\
 &  & \times\left(2\pi\right)\delta\left(\delta k_{1}^{0}+\delta k_{2}^{0}\right)\left(2\pi\right)^{4}\delta^{(4)}\left(p_{N}+p_{K}+p_{\Lambda}-K_{1}-K_{2}\right)i\left(\delta\mathbf{k}_{2,x}+\frac{1}{2}i\alpha^{2}\mathbf{b}_{x}-\frac{1}{2}i\alpha^{2}\mathbf{b}_{x}\right)\nonumber \\
 & = & \frac{1}{F_{0}^{6}}e^{-\frac{1}{4}\alpha^{2}\mathbf{b}^{2}}\frac{1}{2}\alpha^{2}\mathbf{b}_{x}\int\frac{d^{3}p_{N}}{\left(2\pi\right)^{3}2E_{N}}\frac{d^{3}p_{K}}{\left(2\pi\right)^{3}2E_{K}}\frac{d^{3}p_{\Lambda}}{\left(2\pi\right)^{3}2E_{\Lambda}}\sum_{s_{1},s_{2}}\int\frac{d^{3}K_{1}}{\left(2\pi\right)^{3}2E_{p}}\frac{d^{3}K_{2}d^{3}\delta k_{2}}{\left(2\pi\right)^{6}2E_{p}}\nonumber \\
 &  & \times\frac{\left(8\pi\right)^{3}}{\alpha^{6}}\exp\left[-\frac{2\left(\mathbf{K}_{1}-\mathbf{p}_{1}\right)^{2}+2\left(\mathbf{K}_{2}-\mathbf{p}_{2}\right)^{2}+\left(\delta\mathbf{k}_{2}+\frac{1}{2}i\alpha^{2}\mathbf{b}\right)^{2}}{\alpha^{2}}\right]\nonumber \\
 &  & \times\left(2\pi\right)\delta\left(\delta k_{1}^{0}+\delta k_{2}^{0}\right)\left(2\pi\right)^{4}\delta^{(4)}\left(p_{N}+p_{K}+p_{\Lambda}-K_{1}-K_{2}\right)\nonumber \\
 & = & e^{-\frac{1}{4}\alpha^{2}\mathbf{b}^{2}}\frac{1}{2}\alpha^{2}\mathbf{b}_{x}I_{\mathrm{space}},\label{eq:pol-der}
\end{eqnarray}
where we have used $\int_{-\infty}^{\infty}dx\,x\exp(x^{2}/\alpha^{2})=0$
in the second equality, and $I_{\mathrm{space}}$ is defined in Eq.
(\ref{eq:I-space}).

In Eq. (\ref{eq:pp-tot}), the integral function is a constant, which
can be simplified as
\begin{eqnarray}
 &  & \frac{1}{F_{0}^{6}}\int\frac{d^{3}p_{N}}{\left(2\pi\right)^{3}2E_{N}}\frac{d^{3}p_{K}}{\left(2\pi\right)^{3}2E_{K}}\frac{d^{3}p_{\Lambda}}{\left(2\pi\right)^{3}2E_{\Lambda}}\sum_{s_{1},s_{2}}\int\frac{d^{3}K_{1}d^{3}\delta k_{1}}{\left(2\pi\right)^{6}2E_{p}}\frac{d^{3}K_{2}d^{3}\delta k_{2}}{\left(2\pi\right)^{6}2E_{p}}\nonumber \\
 &  & \times\frac{\left(8\pi\right)^{3}}{\alpha^{6}}\exp\left[-\frac{2\left(\mathbf{K}_{1}-\mathbf{p}_{1}\right)^{2}+2\left(\mathbf{K}_{2}-\mathbf{p}_{2}\right)^{2}+\frac{1}{2}\delta\mathbf{k}_{1}^{2}+\frac{1}{2}\delta\mathbf{k}_{2}^{2}}{\alpha^{2}}\right]e^{-i\mathbf{b}\cdot\delta\mathbf{k}_{2}}\nonumber \\
 &  & \times\left(2\pi\right)^{4}\delta^{(4)}\left(\delta k_{1}+\delta k_{2}\right)\left(2\pi\right)^{4}\delta^{(4)}\left(p_{N}+p_{K}+p_{\Lambda}-K_{1}-K_{2}\right)\nonumber \\
 & = & \frac{1}{F_{0}^{6}}\int\frac{d^{3}p_{N}}{\left(2\pi\right)^{3}2E_{N}}\frac{d^{3}p_{K}}{\left(2\pi\right)^{3}2E_{K}}\frac{d^{3}p_{\Lambda}}{\left(2\pi\right)^{3}2E_{\Lambda}}\sum_{s_{1},s_{2}}\int\frac{d^{3}K_{1}}{\left(2\pi\right)^{3}2E_{p}}\frac{d^{3}K_{2}d^{3}\delta k_{2}}{\left(2\pi\right)^{6}2E_{p}}\nonumber \\
 &  & \times\frac{\left(8\pi\right)^{3}}{\alpha^{6}}\exp\left[-\frac{2\left(\mathbf{K}_{1}-\mathbf{p}_{1}\right)^{2}+2\left(\mathbf{K}_{2}-\mathbf{p}_{2}\right)^{2}}{\alpha^{2}}-\frac{1}{\alpha^{2}}\left(\delta\mathbf{k}_{2}+\frac{1}{2}i\alpha^{2}\mathbf{b}\right)^{2}-\frac{1}{4}\alpha^{2}\mathbf{b}^{2}\right]\nonumber \\
 &  & \times\left(2\pi\right)\delta\left(\delta k_{1}^{0}+\delta k_{2}^{0}\right)\left(2\pi\right)^{4}\delta^{(4)}\left(p_{N}+p_{K}+p_{\Lambda}-K_{1}-K_{2}\right)\nonumber \\
 & = & e^{-\frac{1}{4}\alpha^{2}\mathbf{b}^{2}}I_{\mathrm{space}}.\label{eq:tot-der}
\end{eqnarray}
Utilizing Eqs.~(\ref{eq:pol-der}) and (\ref{eq:tot-der}), Eqs.~(\ref{eq:pp-pol}) and (\ref{eq:pp-tot})
can be derived in a straightforward.

Without the near-threshold approximation, the integral function is
a function of final momenta, so we have to retain the integration
over $\mathbf{p}_{N}$, $\mathbf{p}_{\Lambda}$, and $\mathbf{p}_{K}$
and perform the integrals over $\mathbf{K}_{1}$, $\mathbf{K}_{2}$,
$\delta\mathbf{k}_{1}$, and $\delta\mathbf{k}_{2}$. In Eq.~(\ref{eq:cross-section}),
the integration over $\mathbf{K}_{1}$, $\mathbf{K}_{2}$, $\delta\mathbf{k}_{1}$,
and $\delta\mathbf{k}_{2}$ can be simplified as
\begin{align}
 & \int\frac{d^{3}p_{N}}{\left(2\pi\right)^{3}2E_{N}}\frac{d^{3}p_{K}}{\left(2\pi\right)^{3}2E_{K}}\frac{d^{3}p_{\Lambda}}{\left(2\pi\right)^{3}2E_{\Lambda}}\int\frac{d^{3}K_{1}d^{3}\delta k_{1}}{\left(2\pi\right)^{6}2E_{p}}\frac{d^{3}K_{2}d^{3}\delta k_{2}}{\left(2\pi\right)^{6}2E_{p}}\nonumber \\
 & \times\frac{\left(8\pi\right)^{3}}{\alpha^{6}}\exp\left[-\frac{2\left(\mathbf{K}_{1}-\mathbf{p}_{1}\right)^{2}+2\left(\mathbf{K}_{2}-\mathbf{p}_{2}\right)^{2}+\frac{1}{2}\delta\mathbf{k}_{1}^{2}+\frac{1}{2}\delta\mathbf{k}_{2}^{2}}{\alpha^{2}}\right]e^{-i\mathbf{b}\cdot\delta\mathbf{k}_{2}}\nonumber \\
 & \times\left(2\pi\right)^{4}\delta^{(4)}\left(\delta k_{1}+\delta k_{2}\right)\left(2\pi\right)^{4}\delta^{(4)}\left(p_{N}+p_{K}+p_{\Lambda}-K_{1}-K_{2}\right)\nonumber \\
 & \times M\left(k_{1},s_{1};k_{2},s_{2}\rightarrow p_{N},r_{N};p_{\Lambda},r_{\Lambda};p_{K}\right)M^{*}\left(k_{1}^{\prime},s_{1};k_{2}^{\prime},s_{2}\rightarrow p_{N},r_{N};p_{\Lambda},r_{\Lambda};p_{K}\right)\nonumber \\
\approx & \int\frac{d^{3}p_{N}}{\left(2\pi\right)^{3}2E_{N}}\frac{d^{3}p_{K}}{\left(2\pi\right)^{3}2E_{K}}\frac{d^{3}p_{\Lambda}}{\left(2\pi\right)^{3}2E_{\Lambda}}\int\frac{d^{3}K_{1}}{\left(2\pi\right)^{3}2E_{p}}\frac{d^{3}K_{2}d^{3}\delta k_{2}}{\left(2\pi\right)^{6}2E_{p}}\nonumber \\
 & \times\frac{\left(8\pi\right)^{3}}{\alpha^{6}}\exp\left[-\frac{2\left(\mathbf{K}_{1}-\mathbf{p}_{1}\right)^{2}+2\left(\mathbf{K}_{2}-\mathbf{p}_{2}\right)^{2}}{\alpha^{2}}-\frac{1}{\alpha^{2}}\left(\delta\mathbf{k}_{2}+\frac{1}{2}i\alpha^{2}\mathbf{b}\right)^{2}-\frac{1}{4}\alpha^{2}\mathbf{b}^{2}\right]\nonumber \\
 & \times\left(2\pi\right)\delta\left(\delta k_{1}^{0}+\delta k_{2}^{0}\right)\left(2\pi\right)^{4}\delta^{(4)}\left(p_{N}+p_{K}+p_{\Lambda}-K_{1}-K_{2}\right)\nonumber \\
 & \times M\left(\mathbf{K}_{1}-\frac{1}{2}\left(\delta\mathbf{k}_{2}+\frac{1}{2}i\alpha^{2}\mathbf{b}-\frac{1}{2}i\alpha^{2}\mathbf{b}\right),s_{1};\mathbf{K}_{2}+\frac{1}{2}\left(\delta\mathbf{k}_{2}+\frac{1}{2}i\alpha^{2}\mathbf{b}-\frac{1}{2}i\alpha^{2}\mathbf{b}\right),s_{2}\rightarrow p_{N},r_{N};p_{\Lambda},r_{\Lambda};p_{K}\right)\nonumber \\
 & \times M^{*}\left(\mathbf{K}_{1}+\frac{1}{2}\left(\delta\mathbf{k}_{2}+\frac{1}{2}i\alpha^{2}\mathbf{b}-\frac{1}{2}i\alpha^{2}\mathbf{b}\right),s_{1};\mathbf{K}_{2}-\frac{1}{2}\left(\delta\mathbf{k}_{2}+\frac{1}{2}i\alpha^{2}\mathbf{b}-\frac{1}{2}i\alpha^{2}\mathbf{b}\right),s_{2}\rightarrow p_{N},r_{N};p_{\Lambda},r_{\Lambda};p_{K}\right)\nonumber \\
\approx & \frac{\alpha^{2}}{4\pi}\frac{1}{\left(2E_{p}\right)^{2}\left(\frac{\mathbf{K}_{1}}{E_{k1}}-\frac{\mathbf{K}_{2}}{E_{k2}}\right)}e^{-\frac{1}{4}\alpha^{2}\mathbf{b}^{2}}\int\frac{d^{3}p_{N}}{\left(2\pi\right)^{3}2E_{N}}\frac{d^{3}p_{K}}{\left(2\pi\right)^{3}2E_{K}}\frac{d^{3}p_{\Lambda}}{\left(2\pi\right)^{3}2E_{\Lambda}}\int\frac{d^{3}K_{1}}{\left(2\pi\right)^{3}}\frac{d^{3}K_{2}}{\left(2\pi\right)^{3}}\nonumber \\
 & \times\frac{\left(8\pi\right)^{3}}{\alpha^{6}}\exp\left[-\frac{2\left(\mathbf{K}_{1}-\mathbf{p}_{1}\right)^{2}+2\left(\mathbf{K}_{2}-\mathbf{p}_{2}\right)^{2}}{\alpha^{2}}\right]\nonumber \\
 & \times\left(2\pi\right)^{4}\delta^{(4)}\left(p_{N}+p_{K}+p_{\Lambda}-K_{1}-K_{2}\right)\nonumber \\
 & \times M\left(\mathbf{K}_{1}+\frac{1}{4}i\alpha^{2}\mathbf{b},s_{1};\mathbf{K}_{2}-\frac{1}{4}i\alpha^{2}\mathbf{b},s_{2}\rightarrow p_{N},r_{N};p_{\Lambda},r_{\Lambda};p_{K}\right)\nonumber \\
 & \times M^{*}\left(\mathbf{K}_{1}-\frac{1}{4}i\alpha^{2}\mathbf{b},s_{1};\mathbf{K}_{2}+\frac{1}{4}i\alpha^{2}\mathbf{b},s_{2}\rightarrow p_{N},r_{N};p_{\Lambda},r_{\Lambda};p_{K}\right)\nonumber \\
\approx & \frac{\alpha^{2}}{4\pi}\frac{1}{\left(2E_{p}\right)^{2}\left(\frac{\mathbf{K}_{1}}{E_{k1}}-\frac{\mathbf{K}_{2}}{E_{k2}}\right)}e^{-\frac{1}{4}\alpha^{2}\mathbf{b}^{2}}\int\frac{d^{3}p_{N}}{\left(2\pi\right)^{3}2E_{N}}\frac{d^{3}p_{K}}{\left(2\pi\right)^{3}2E_{K}}\frac{d^{3}p_{\Lambda}}{\left(2\pi\right)^{3}2E_{\Lambda}}\nonumber \\
 & \times\left(2\pi\right)^{4}\delta^{(4)}\left(p_{N}+p_{K}+p_{\Lambda}-K_{1}-K_{2}\right)\nonumber \\
 & \times M\left(\mathbf{p}_{1}+\frac{1}{4}i\alpha^{2}\mathbf{b},s_{1};\mathbf{p}_{2}-\frac{1}{4}i\alpha^{2}\mathbf{b},s_{2}\rightarrow p_{N},r_{N};p_{\Lambda},r_{\Lambda};p_{K}\right)\nonumber \\
 & \times M^{*}\left(\mathbf{p}_{1}-\frac{1}{4}i\alpha^{2}\mathbf{b},s_{1};\mathbf{p}_{2}+\frac{1}{4}i\alpha^{2}\mathbf{b},s_{2}\rightarrow p_{N},r_{N};p_{\Lambda},r_{\Lambda};p_{K}\right).
\end{align}

\section{Scattering amplitudes of $NN\rightarrow N\Lambda K$ at energies higher than the $\Lambda$ production threshold \label{sec:coefficients-gh}}

At collision energies higher than the threshold energy for $\Lambda$ production, the three-momenta of the outgoing particles $\mathbf{p}_{N}$, $\mathbf{p}_{\Lambda}$, $\mathbf{p}_{K}$ in the process $NN\rightarrow N\Lambda K$ are non-vanishing.
At the leading-order in $\alpha$, the scattering amplitudes in Eqs.~(\ref{eq:M-pp}) and (\ref{eq:M-pn}) can be put into more general forms
\begin{align}
 & i\mathcal{M}_{{\rm pp}}^{\prime}\left(k_{1},s_{1};k_{2},s_{2}\rightarrow p_{N},r_{N};p_{\Lambda},r_{\Lambda};p_{K}\right)\nonumber \\
= & \frac{1}{2F_{0}^{3}}\left[\overline{u}(p_{N},r_{N})\gamma_{5}u_{p}(k_{1},s_{1})\overline{u}(p_{\Lambda},r_{\Lambda})\left(G_{1,\mathrm{pp}}\cancel{p}_{K}+H_{1,\mathrm{pp}}\right)u_{p}(k_{2},s_{2})\right.\nonumber \\
 & \left.+\overline{u}(p_{\Lambda},r_{\Lambda})\gamma_{5}u_{p}(k_{1},s_{1})\overline{u}(p_{N},r_{N})\left(G_{2,\mathrm{pp}}\cancel{p}_{K}+H_{2,\mathrm{pp}}\right)u_{p}(k_{2},s_{2})\right]-k_{1}\leftrightarrow k_{2},\label{eq:M-pp-precise}
\end{align}
and
\begin{align}
 & i\mathcal{M}_{{\rm pn}}^{\prime}\left(k_{1},s_{1};k_{2},s_{2}\rightarrow p_{N},r_{N};p_{\Lambda},r_{\Lambda};p_{K}\right)\nonumber \\
= & \frac{1}{2F_{0}^{3}}\left[\overline{u}(p_{N},r_{N})\gamma_{5}u_{p}(k_{1},s_{1})\overline{u}(p_{\Lambda},r_{\Lambda})\left(G_{1,\mathrm{pn}}\cancel{p}_{K}+H_{1,\mathrm{pn}}\right)u_{n}(k_{2},s_{2})\right.\nonumber \\
 & +\overline{u}(p_{N},r_{N})\gamma_{5}u_{n}(k_{2},s_{2})\overline{u}(p_{\Lambda},r_{\Lambda})\left(G_{2,\mathrm{pn}}\cancel{p}_{K}+H_{2,\mathrm{pn}}\right)u_{p}(k_{1},s_{1})\nonumber \\
 & +\overline{u}(p_{\Lambda},r_{\Lambda})\gamma_{5}u_{p}(k_{1},s_{1})\overline{u}(p_{N},r_{N})\left(G_{3,\mathrm{pn}}\cancel{p}_{K}+H_{3,\mathrm{pn}}\right)u_{n}(k_{2},s_{2})\nonumber \\
 & \left.+\overline{u}(p_{\Lambda},r_{\Lambda})\gamma_{5}u_{n}(k_{2},s_{2})\overline{u}(p_{N},r_{N})\left(G_{4,\mathrm{pn}}\cancel{p}_{K}+H_{4,\mathrm{pn}}\right)u_{p}(k_{1},s_{1})\right].\label{eq:M-pn-precise}
\end{align}
The coefficients $G$ and $H$ in Eqs.~(\ref{eq:M-pp-precise}), (\ref{eq:M-pn-precise})
can be derived straightforwardly from the Feynman diagrams in Figs.~\ref{fig:pp-diagrams} and \ref{fig:pn-diagrams},
\begin{align}
G_{1,\mathrm{pp}} & =\frac{1}{\sqrt{3}}\left(D-3F\right)m_{N}\frac{1}{\left(k_{1}-p_{N}\right)^{2}-m_{\eta}^{2}}\nonumber \\
 & \times\left\{ \frac{3}{2}+\frac{1}{6}\left(D+3F\right)\left(D-3F\right)\frac{1}{\left(p_{K}+p_{\Lambda}\right)^{2}-m_{N}^{2}}\left[\left(p_{K}+p_{\Lambda}\right)^{2}+m_{N}^{2}+2m_{N}m_{\Lambda}\right]\right.\nonumber \\
 & \left.+\frac{1}{3}D\left(D+3F\right)\frac{1}{\left(k_{2}-p_{K}\right)^{2}-m_{\Lambda}^{2}}\left[2k_{2}\cdot p_{K}-m_{K}^{2}-\left(m_{N}+m_{\Lambda}\right)^{2}\right]\right\} \nonumber \\
 & -\frac{1}{\sqrt{3}}\left(D+F\right)m_{N}\frac{1}{\left(k_{1}-p_{N}\right)^{2}-m_{\pi}^{2}}\nonumber \\
 & \times\left\{ \frac{3}{2}-\frac{1}{2}\left(D+3F\right)\left(D+F\right)\frac{1}{\left(p_{K}+p_{\Lambda}\right)^{2}-m_{N}^{2}}\left[\left(p_{K}+p_{\Lambda}\right)^{2}+m_{N}^{2}+2m_{N}m_{\Lambda}\right]\right.\nonumber \\
 & \left.+D\left(D-F\right)\frac{1}{\left(k_{2}-p_{K}\right)^{2}-m_{\Sigma}^{2}}\left[2k_{2}\cdot p_{K}-m_{K}^{2}-\left(m_{N}+m_{\Lambda}\right)\left(m_{N}+m_{\Sigma}\right)\right]\right\}
\end{align}
\begin{align}
H_{1,\mathrm{pp}} & =\frac{1}{\sqrt{3}}\left(D-3F\right)m_{N}\frac{1}{\left(k_{1}-p_{N}\right)^{2}-m_{\eta}^{2}}\nonumber \\
 & \times\left\{ \frac{3}{4}\left(m_{\Lambda}-m_{N}\right)-\frac{1}{6}\left(D+3F\right)\left(D-3F\right)\frac{1}{\left(p_{K}+p_{\Lambda}\right)^{2}-m_{N}^{2}}2m_{N}\left(m_{K}^{2}+2p_{K}\cdot p_{\Lambda}\right)\right.\nonumber \\
 & \left.+\frac{1}{3}D\left(D+3F\right)\frac{1}{\left(k_{2}-p_{K}\right)^{2}-m_{\Lambda}^{2}}2m_{\Lambda}\left(2k_{2}\cdot p_{K}-m_{K}^{2}\right)\right\} \nonumber \\
 & -\frac{1}{\sqrt{3}}\left(D+F\right)m_{N}\frac{1}{\left(k_{1}-p_{N}\right)^{2}-m_{\pi}^{2}}\nonumber \\
 & \times\left\{ \frac{3}{4}\left(m_{\Lambda}-m_{N}\right)+\frac{1}{2}\left(D+3F\right)\left(D+F\right)\frac{1}{\left(p_{K}+p_{\Lambda}\right)^{2}-m_{N}^{2}}2m_{N}\left(m_{K}^{2}+2p_{K}\cdot p_{\Lambda}\right)\right.\nonumber \\
 & \left.+D\left(D-F\right)\frac{1}{\left(k_{2}-p_{K}\right)^{2}-m_{\Sigma}^{2}}\left(m_{\Lambda}+m_{\Sigma}\right)\left(2k_{2}\cdot p_{K}-m_{K}^{2}\right)\right\}
\end{align}
\begin{align}
G_{2,\mathrm{pp}} & =-\frac{1}{2\sqrt{3}}\left(D+3F\right)\left(m_{N}+m_{\Lambda}\right)\frac{1}{\left(k_{1}-p_{\Lambda}\right)^{2}-m_{K}^{2}}\nonumber \\
 & \times\left\{ 2+\frac{1}{2}\left(D-F\right)^{2}\frac{1}{\left(k_{2}-p_{K}\right)^{2}-m_{\Sigma}^{2}}\left[2k_{2}\cdot p_{K}-m_{K}^{2}-2m_{N}\left(m_{N}+m_{\Sigma}\right)\right]\right.\nonumber \\
 & \left.+\frac{1}{6}\left(D+3F\right)^{2}\frac{1}{\left(k_{2}-p_{K}\right)^{2}-m_{\Lambda}^{2}}\left[2k_{2}\cdot p_{K}-m_{K}^{2}-2m_{N}\left(m_{N}+m_{\Lambda}\right)\right]\right\}
\end{align}
\begin{align}
H_{2,\mathrm{pp}} & =-\frac{1}{2\sqrt{3}}\left(D+3F\right)\left(m_{N}+m_{\Lambda}\right)\frac{1}{\left(k_{1}-p_{\Lambda}\right)^{2}-m_{K}^{2}}\nonumber \\
 & \times\left\{ \frac{1}{2}\left(D-F\right)^{2}\frac{1}{\left(k_{2}-p_{K}\right)^{2}-m_{\Sigma}^{2}}\left(m_{N}+m_{\Sigma}\right)\left(2k_{2}\cdot p_{K}-m_{K}^{2}\right)\right.\nonumber \\
 & \left.+\frac{1}{6}\left(D+3F\right)^{2}\frac{1}{\left(k_{2}-p_{K}\right)^{2}-m_{\Lambda}^{2}}\left(m_{N}+m_{\Lambda}\right)\left(2k_{2}\cdot p_{K}-m_{K}^{2}\right)\right\}
\end{align}
\begin{align}
G_{1,\mathrm{pn}} & =\frac{1}{2\sqrt{3}}\left(D-3F\right)2m_{N}\frac{1}{\left(k_{1}-p_{N}\right)^{2}-m_{\eta}^{2}}\nonumber \\
 & \times\left\{ \frac{3}{2}+\frac{1}{6}\left(D+3F\right)\left(D-3F\right)\frac{1}{\left(p_{K}+p_{\Lambda}\right)^{2}-m_{N}^{2}}\left[\left(p_{K}+p_{\Lambda}\right)^{2}+m_{N}^{2}+2m_{\Lambda}m_{N}\right]\right.\nonumber \\
 & \left.+\frac{1}{3}D\left(D+3F\right)\frac{1}{\left(k_{2}-p_{K}\right)^{2}-m_{\Lambda}^{2}}\left[2k_{2}\cdot p_{K}-m_{K}^{2}-\left(m_{N}+m_{\Lambda}\right)^{2}\right]\right\} \nonumber \\
 & +\frac{1}{2}\left(D+F\right)2m_{N}\frac{1}{\left(k_{1}-p_{N}\right)^{2}-m_{\pi}^{2}}\nonumber \\
 & \times\left\{ \frac{\sqrt{3}}{2}-\frac{1}{2\sqrt{3}}\left(D+3F\right)\left(D+F\right)\frac{1}{\left(p_{K}+p_{\Lambda}\right)^{2}-m_{N}^{2}}\left[\left(p_{K}+p_{\Lambda}\right)^{2}+m_{N}^{2}+2m_{\Lambda}m_{N}\right]\right.\nonumber \\
 & \left.+\frac{1}{\sqrt{3}}D\left(D-F\right)\frac{1}{\left(k_{2}-p_{K}\right)^{2}-m_{\Sigma}^{2}}\left[2k_{2}\cdot p_{K}-m_{K}^{2}-\left(m_{N}+m_{\Lambda}\right)\left(m_{N}+m_{\Sigma}\right)\right]\right\}
\end{align}
\begin{align}
H_{1,\mathrm{pn}} & =\frac{1}{2\sqrt{3}}\left(D-3F\right)2m_{N}\frac{1}{\left(k_{1}-p_{N}\right)^{2}-m_{\eta}^{2}}\nonumber \\
 & \times\left\{ \frac{3}{4}\left(m_{\Lambda}-m_{N}\right)-\frac{1}{6}\left(D+3F\right)\left(D-3F\right)\frac{1}{\left(p_{K}+p_{\Lambda}\right)^{2}-m_{N}^{2}}2m_{N}\left(2p_{\Lambda}\cdot p_{K}+m_{K}^{2}\right)\right.\nonumber \\
 & \left.+\frac{1}{3}D\left(D+3F\right)\frac{1}{\left(k_{2}-p_{K}\right)^{2}-m_{\Lambda}^{2}}2m_{\Lambda}\left(2k_{2}\cdot p_{K}-m_{K}^{2}\right)\right\} \nonumber \\
 & +\frac{1}{2}\left(D+F\right)2m_{N}\frac{1}{\left(k_{1}-p_{N}\right)^{2}-m_{\pi}^{2}}\nonumber \\
 & \times\left\{ \frac{\sqrt{3}}{4}\left(m_{\Lambda}-m_{N}\right)+\frac{1}{2\sqrt{3}}\left(D+3F\right)\left(D+F\right)\frac{1}{\left(p_{K}+p_{\Lambda}\right)^{2}-m_{N}^{2}}2m_{N}\left(2p_{\Lambda}\cdot p_{K}+m_{K}^{2}\right)\right.\nonumber \\
 & \left.+\frac{1}{\sqrt{3}}D\left(D-F\right)\frac{1}{\left(k_{2}-p_{K}\right)^{2}-m_{\Sigma}^{2}}\left(m_{\Lambda}+m_{\Sigma}\right)\left(2k_{2}\cdot p_{K}-m_{K}^{2}\right)\right\}
\end{align}
\begin{align}
G_{2,\mathrm{pn}} & =\frac{1}{\sqrt{2}}\left(D+F\right)2m_{N}\frac{1}{\left(k_{2}-p_{N}\right)^{2}-m_{\pi}^{2}}\nonumber \\
 & \times\left\{ \frac{\sqrt{3}}{\sqrt{2}}-\frac{1}{\sqrt{6}}\left(D+3F\right)\left(D+F\right)\frac{1}{\left(p_{K}+p_{\Lambda}\right)^{2}-m_{N}^{2}}\left[\left(p_{K}+p_{\Lambda}\right)^{2}+m_{N}^{2}+2m_{\Lambda}m_{N}\right]\right.\nonumber \\
 & \left.+\frac{2}{\sqrt{6}}D\left(D-F\right)\frac{1}{\left(k_{1}-p_{K}\right)^{2}-m_{\Sigma}^{2}}\left[2k_{1}\cdot p_{K}-m_{K}^{2}-\left(m_{N}+m_{\Lambda}\right)\left(m_{N}+m_{\Sigma}\right)\right]\right\}
\end{align}
\begin{align}
H_{2,\mathrm{pn}} & =\frac{1}{\sqrt{2}}\left(D+F\right)2m_{N}\frac{1}{\left(k_{2}-p_{N}\right)^{2}-m_{\pi}^{2}}\nonumber \\
 & \times\left\{ \frac{\sqrt{3}}{2\sqrt{2}}\left(m_{\Lambda}-m_{N}\right)+\frac{1}{\sqrt{6}}\left(D+3F\right)\left(D+F\right)\frac{1}{\left(p_{K}+p_{\Lambda}\right)^{2}-m_{N}^{2}}2m_{N}\left(2p_{\Lambda}\cdot p_{K}+m_{K}^{2}\right)\right.\nonumber \\
 & \left.+\frac{2}{\sqrt{6}}D\left(D-F\right)\frac{1}{\left(k_{1}-p_{K}\right)^{2}-m_{\Sigma}^{2}}\left(m_{\Lambda}+m_{\Sigma}\right)\left(2k_{2}\cdot p_{K}-m_{K}^{2}\right)\right\}
\end{align}
\begin{align}
G_{3,\mathrm{pn}} & =-\frac{1}{2\sqrt{3}}\left(D+3F\right)\left(m_{\Lambda}+m_{N}\right)\frac{1}{\left(k_{1}-p_{\Lambda}\right)^{2}-m_{K}^{2}}\nonumber \\
 & \times\left\{ 1+\frac{1}{6}\left(D+3F\right)^{2}\frac{1}{\left(k_{2}-p_{K}\right)^{2}-m_{\Lambda}^{2}}\left[2k_{2}\cdot p_{K}-m_{K}^{2}-2m_{N}\left(m_{N}+m_{\Lambda}\right)\right]\right.\nonumber \\
 & \left.-\frac{1}{2}\left(D-F\right)^{2}\frac{1}{\left(k_{2}-p_{K}\right)^{2}-m_{\Sigma}^{2}}\left[2k_{2}\cdot p_{K}-m_{K}^{2}-2m_{N}\left(m_{N}+m_{\Sigma}\right)\right]\right\}
\end{align}
\begin{align}
H_{3,\mathrm{pn}} & =-\frac{1}{2\sqrt{3}}\left(D+3F\right)\left(m_{\Lambda}+m_{N}\right)\frac{1}{\left(k_{1}-p_{\Lambda}\right)^{2}-m_{K}^{2}}\nonumber \\
 & \times\left\{ \frac{1}{6}\left(D+3F\right)^{2}\frac{1}{\left(k_{2}-p_{K}\right)^{2}-m_{\Lambda}^{2}}\left(m_{N}+m_{\Lambda}\right)\left(2k_{2}\cdot p_{K}-m_{K}^{2}\right)\right.\nonumber \\
 & \left.-\frac{1}{2}\left(D-F\right)^{2}\frac{1}{\left(k_{2}-p_{K}\right)^{2}-m_{\Sigma}^{2}}\left(m_{N}+m_{\Sigma}\right)\left(2k_{2}\cdot p_{K}-m_{K}^{2}\right)\right\}
\end{align}
\begin{align}
G_{4,\mathrm{pn}} & =\frac{1}{2\sqrt{3}}\left(D+3F\right)\left(m_{\Lambda}+m_{N}\right)\frac{1}{\left(k_{2}-p_{\Lambda}\right)^{2}-m_{K}^{2}}\nonumber \\
 & \times\left\{ 1+\left(D-F\right)^{2}\frac{1}{\left(k_{1}-p_{K}\right)^{2}-m_{\Sigma}^{2}}\left[2k_{1}\cdot p_{K}-m_{K}^{2}-2m_{N}\left(m_{N}+m_{\Sigma}\right)\right]\right\}
\end{align}
\begin{align}
H_{4,\mathrm{pn}} & =\frac{1}{2\sqrt{3}}\left(D+3F\right)\left(m_{\Lambda}+m_{N}\right)\frac{1}{\left(k_{2}-p_{\Lambda}\right)^{2}-m_{K}^{2}}\nonumber \\
 & \times\left\{ \left(D-F\right)^{2}\frac{1}{\left(k_{1}-p_{K}\right)^{2}-m_{\Sigma}^{2}}\left(m_{N}+m_{\Sigma}\right)\left(2k_{1}\cdot p_{K}-m_{K}^{2}\right)\right\}
\end{align}

The integration in Eq.~(\ref{eq:I-space}) is no longer constant as in the NTA. Up to leading order in $\alpha$, the polarized and total cross sections at fixed impact parameter can be put into the forms
\begin{align}
\frac{d^{2}\sigma_{\mathrm{pol}}}{d^{2}\mathbf{b}}= & \frac{\alpha^{2}}{4\pi}\frac{e^{-\frac{1}{4}\alpha^{2}\mathbf{b}^{2}}}{\left(2E_{p}\right)^{2}\left|\mathbf{v}_{1}-\mathbf{v}_{2}\right|}(2\pi)^{4} \int\frac{d^{3}p_{N}}{\left(2\pi\right)^{3}2E_{N}}\frac{d^{3}p_{K}}{\left(2\pi\right)^{3}2E_{K}}\frac{d^{3}p_{\Lambda}}{\left(2\pi\right)^{3}2E_{\Lambda}}\delta^{(4)}\left(p_{N}+p_{K}+p_{\Lambda}-k_{1}-k_{2}\right)\nonumber \\
 & \times\sum_{s_{1},s_{2},r_{N},r_{\Lambda}} r_{\Lambda}\mathcal{M}\left(k_{1},s_{1};k_{2},s_{2}\rightarrow p_{N},r_{N};p_{\Lambda},r_{\Lambda};p_{K}\right)\mathcal{M}^{*}\left(k_{1}^{\prime},s_{1};k_{2}^{\prime},s_{2}\rightarrow p_{N},r_{N};p_{\Lambda},r_{\Lambda};p_{K}\right)\;,\label{eq:cross-section-pol-1}
\end{align}
and
\begin{align}
\frac{d^{2}\sigma_{\mathrm{tot}}}{d^{2}\mathbf{b}}= & \frac{\alpha^{2}}{4\pi}\frac{e^{-\frac{1}{4}\alpha^{2}\mathbf{b}^{2}}}{\left(2E_{p}\right)^{2}\left|\mathbf{v}_{1}-\mathbf{v}_{2}\right|}(2\pi)^{4} \int\frac{d^{3}p_{N}}{\left(2\pi\right)^{3}2E_{N}}\frac{d^{3}p_{K}}{\left(2\pi\right)^{3}2E_{K}}\frac{d^{3}p_{\Lambda}}{\left(2\pi\right)^{3}2E_{\Lambda}}\delta^{(4)}\left(p_{N}+p_{K}+p_{\Lambda}-k_{1}-k_{2}\right)\nonumber \\
 & \times\sum_{s_{1},s_{2},r_{N},r_{\Lambda}}\left|\mathcal{M}\left(p_{1},s_{1};p_{2},s_{2}\rightarrow p_{N},r_{N};p_{\Lambda},r_{\Lambda};p_{K}\right)\right|^{2}\;,
 \label{eq:cross-section-tot-1}
\end{align}
where
\begin{align}
 & \mathbf{v}_{1}-\mathbf{v}_{2}=\frac{1}{E_{p}}(\mathbf{p}_{1}-\mathbf{p}_{2})\;,\nonumber \\
 & p_{1}=(E_{p1},\mathbf{p}_{1}),\;p_{2}=(E_{p2},\mathbf{p}_{2})\;,\nonumber \\
 & E_{pi}=\sqrt{\mathbf{p}_{i}^{2}+m_{N}^{2}}\;\;(i=1,2)\;,\nonumber \\
 & k_{1}=\left(E_{p1},\;\mathbf{p}_{1}+\frac{1}{4}i\alpha^{2}\mathbf{b}\right)\;,\nonumber \\
 & k_{1}^{\prime}=\left(E_{p1},\;\mathbf{p}_{1}-\frac{1}{4}i\alpha^{2}\mathbf{b}\right)\;,\nonumber \\
 & k_{2}=\left(E_{p2},\;\mathbf{p}_{2}-\frac{1}{4}i\alpha^{2}\mathbf{b}\right)\;,\nonumber \\
 & k_{2}^{\prime}=\left(E_{p2},\;\mathbf{p}_{2}+\frac{1}{4}i\alpha^{2}\mathbf{b}\right)\;.
\label{wave-packet-momenta}
\end{align}

\end{widetext}

 \bibliographystyle{h-physrev}
\bibliography{citation}

\end{document}